\documentclass[aps,prd,12pt,preprint,superscriptaddress,preprintnumbers,nofootinbib,floatfix,longbibliography]{revtex4-1}

\usepackage[T1]{fontenc}
\usepackage[utf8]{inputenc}
\usepackage[english]{babel}
\usepackage{amsmath,amsthm,amssymb,amsfonts,mathrsfs,amsbsy,bm}
\usepackage{tensor}
\usepackage{slashed}
 \usepackage{mathrsfs,tikz} 
\usepackage{esint}
\usepackage[a4paper, margin=1.5cm]{geometry}
\usepackage{cancel}
\usepackage{placeins}
\usepackage{graphicx}
\usepackage{multirow}
\usepackage{array}
\usepackage{booktabs}
\usepackage{makecell}
\usepackage{xcolor}
\colorlet{BLUE}{blue}
\usepackage{tikz}
\usetikzlibrary{quotes,angles,arrows,decorations.markings,decorations.pathmorphing}
\usepackage{hyperref}
\hypersetup{colorlinks=true,breaklinks=true,citecolor=blue,linkcolor=[rgb]{0,0.5,0.9},urlcolor=blue}
\graphicspath{{figures/}}

\newcommand{\be}{\begin{equation}}
\newcommand{\ee}{\end{equation}}
\newcommand{\Be}{\begin{eqnarray}}
\newcommand{\Ee}{\end{eqnarray}}

\newcommand{\mincir}{\raise-3.truept\hbox{\rlap{\hbox{$\sim$}}\raise4.truept\hbox{$<$}\ }}
\newcommand{\magcir}{\raise-3.truept\hbox{\rlap{\hbox{$\sim$}}\raise4.truept\hbox{$>$}\ }}

\providecommand{\U}[1]{}

\newcommand{\ie}{\begin{equation}}
\newcommand{\fe}{\end{equation}}
\newcommand{\se}{\begin{eqnarray}}
\newcommand{\ff}{\end{eqnarray}}

\begin{document}
\emergencystretch=4em
\usetikzlibrary{arrows.meta,patterns}


\title{Horizon geometry from the photon counts of an oriented falling atom}

\author{A. A. Ara\'{u}jo Filho}
\email{dilto@fisica.ufc.br}
\affiliation{Departamento de F\'isica, Universidade Federal da Para\'iba, Caixa Postal 5008, 58051--970, Jo\~ao Pessoa, Para\'iba, Brazil.}
\affiliation{Departamento de F\'isica, Universidade Federal de Campina Grande, Caixa Postal 10071, 58429--900 Campina Grande, Para\'iba, Brazil.}
\affiliation{Center for Theoretical Physics, Khazar University, 41 Mehseti Street, Baku, AZ-1096, Azerbaijan.}

\author{N.~Heidari}
\email{heidari.n@gmail.com }

\affiliation{Departamento de F\'isica, Universidade Federal de Campina Grande, Caixa Postal 10071, 58429--900 Campina Grande, Para\'iba, Brazil.}

\affiliation{Center for Theoretical Physics, Khazar University, 41 Mehseti Street, Baku, AZ-1096, Azerbaijan.}

\author{P. H. M. Barros}
\email{phmbarros@ufpi.edu.br}
\affiliation{Departamento de F\'{i}sica, Universidade Federal do Piau\'{i} (UFPI), Campus Min. Petr\^{o}nio Portella, Teresina - PI, 64049-550, Brazil}
\affiliation{Departamento de Matemática e F\'{i}sica, Universidade  Estadual do Maranhão (UEMA), Caxias - MA, 65604-380, Brazil}

\date{\today}

\begin{abstract}
We calculate the joint probability that a freely falling atom is excited and a Maxwell photon reaches infinity in a static, spherically symmetric black hole exterior. A radial dipole and a transverse dipole of equal strength interact with the Boulware vacuum during the same finite interval. At fixed photon frequency and angular multipole, transmission cancels from the ratio of radial to transverse coincidences. Near the horizon, the first correction to this ratio depends on the curvature of the radial spacetime and the variation of the areal radius. For Reissner--Nordstr\"om and Simpson--Visser black holes with equal horizon area and temperature, instantaneous sampling gives the same ratio through this order at $2\kappa R_0=1/5$, where $\kappa$ is the surface gravity and $R_0$ the horizon areal radius. For the known common area and temperature, two photon frequencies separate the two geometric coefficients. From the calculated ratios at two window centers we recover the horizon Ricci scalar in each exterior. For counts integrated over a frequency band, the transmission spectrum also enters the ratio. At $2\kappa R_0=0.4$, narrowing the detector band reverses the ordering of the two count ratios at fixed atomic gap.
\end{abstract}
\maketitle

\tableofcontents

\section{Introduction}\label{sec:introduction}

Two spherical black holes can have the same temperature and horizon area while their curvature differs at the horizon. An atom in radial free fall provides a way to ask which of these geometric differences enter a local transition. Its radial electric dipole samples the radial Maxwell field. A transverse dipole samples a different combination of electric and magnetic fields because of the atom's motion. If the photon emitted during the transition is subsequently detected at infinity, its propagation through the exterior also enters the measured counts. We study these two dipole preparations with the same gap, trajectory, and interaction time.

Atomic excitation in curved spacetime depends on the quantum state, trajectory, and interaction with the field \cite{Fulling1973,Davies1975,Unruh1976,Hawking1975,UnruhWald1984}. Scully \textit{et al.} related the excitation of falling atoms to radiation entropy \cite{Scully2018}. The logarithmic phase of an outgoing mode near a simple horizon accounts for the leading thermal factor in scalar calculations of emission and absorption \cite{Camblong2020,Azizi2021Master,Azizi2021Thermodynamics,Azizi2021Kerr}. Extensions include general spherical metrics, quantum corrected charged backgrounds, and scalar coupling through the proper time derivative of the field \cite{Sen2022Equivalence,Sen2022General,Jana2024,PantigOvgun2025Derivative}. In a bumblebee black hole, the excitation probability of a freely falling atom has the same leading thermal factor as in the local acceleration calculation \cite{AraujoLiuHBAR}. For an atom coupled to a scalar field near a Lorentzian non-commutative black hole, the leading emission and absorption probabilities obey detailed balance at the Hawking temperature \cite{AraujoEtAlHBAR}.

Finite switching changes the transition probability even in flat spacetime \cite{Satz2007,LoukoSatz2008}, and it can dominate the inclusive response of an infalling scalar detector \cite{ShallueCarroll2025}. Ng \textit{et al.} evaluated the inclusive response of a falling scalar detector in three Schwarzschild states \cite{Ng2022Infall}. Further calculations examined dimensionally reduced models and extremal horizons \cite{TjoaMann2022,ConroyTaylor2022}.

\"Ovg\"un and Pantig obtained scalar detailed balance for a nonextremal Simpson--Visser black hole \cite{OvgunPantig2026SV}. Pantig, Uktamov, \"Ovg\"un, and Ahmedov subsequently derived finite interaction moments and the regular proper time coefficients of the outgoing phase for Schwarzschild and Simpson--Visser infall \cite{PantigWorldline2026}. Their linear phase coefficient is also present in our electric field. Uktamov \textit{et al.} combined the regular radial mode, the trajectory, and switching in a finite gap correction for a selected scalar channel \cite{Uktamov2026}. For a physical electric dipole, Pantig and \"Ovg\"un studied infall in Schwarzschild spacetime with a massive vector field, identified the preference for transverse polarizations, and discussed transmission and the Maxwell limit \cite{PantigOvgun2026}. In their leading emission probability, the dipole contraction enters a spectral weight.

Perche and Shalabi showed that changing the spatial profile of a scalar detector gives independent measurements of curvature through its excitation probability \cite{PercheShalabi2022}. We use the dipole orientation and the frequency of an escaping photon to measure two geometric coefficients at a spherical horizon. The observable is the ratio of two coincidence probabilities per prepared atom. In each preparation the atom starts in its ground state. We count a coincidence when the atom is found excited and a photon in the selected multipole reaches future null infinity. We sum the magnetic quantum numbers of a fixed multipole and resolve the radial or transverse atomic transition. Physical electromagnetic modes in a static exterior supply the field normalization \cite{CrispinoHiguchiMatsas2001,CrispinoHiguchiMatsas2009}. Related electromagnetic calculations include inclusive transitions of a static radial dipole \cite{ZhouYu2012}, classical radiation spectra for differently oriented falling dipoles \cite{Shatskiy2013}, and photon emission from a freely falling prescribed charge \cite{Brito2024}.

The distinction between radial and transverse transition amplitudes already appears in their leading proper time dependence. If $s$ is the proper time remaining to the horizon, an outgoing multipole has a finite radial electric amplitude and a transverse amplitude proportional to $1/s$ in the freely falling frame. Their count ratio scales as $s_c^2$ for a window centered at $s_c$ with fixed fractional duration and fixed product of the atomic gap and interaction half width. We compare Reissner--Nordstr\"om (RN) and Simpson--Visser (SV) exteriors with equal surface gravity and horizon area. The first correction to the resolved ratio separates their horizon curvatures when sampled at two photon frequencies. Integrating over a common photon band gives a second distinction. At the same atomic gap, the RN ratio can exceed the SV ratio in a broad band even when it is smaller at every sampled frequency.

\section{Geometry and radial free fall} \label{sec:geometry}

\subsection{Horizon geometry}

In units $G=c=\hbar=\epsilon_0=1$, the static spherical exterior has metric
\begin{equation}
\mathrm{d}s^2=-A(r)\mathrm{d}t^2+B(r)\mathrm{d}r^2+C(r)\mathrm{d}\Omega^2,
\label{eq:general-metric}
\end{equation}
where $R(r)=\sqrt{C(r)}$ is the areal radius and $A,B,C>0$ in the exterior. The exterior extends from a regular nonextremal horizon to an asymptotically flat end with open scattering channels at both boundaries. We normalize the Killing time by $A\to1$ at infinity. In an asymptotically areal coordinate $R/r\to1$ and $B\to1$. For the scattering problem we use the tortoise coordinate $z$, defined by $\mathrm{d}z/\mathrm{d}r=\sqrt{B/A}$. For the expansion about the horizon we choose $x$ such that $\mathrm{d}x/\mathrm{d}r=\sqrt{AB}$. In these coordinates the same line element reads
\begin{equation}
\begin{aligned}
\mathrm{d}s^2 &= A(z)(-\mathrm{d}t^2+\mathrm{d}z^2)+R(z)^2\mathrm{d}\Omega^2 = -f(x)\mathrm{d}t^2+\frac{\mathrm{d}x^2}{f(x)}+R(x)^2\mathrm{d}\Omega^2,
\end{aligned}
\label{eq:general-quasiglobal}
\end{equation}
where $f(x)=A(r(x))$. The coordinate $x$ remains regular at a stationary point of $R(x)$.

We place the outer simple horizon at $x=0$, or $r=r_h$. Its areal radius $R_0=R(0)$ fixes the horizon area $A_H=4\pi R_0^2$. The chosen normalization of the Killing time gives the surface gravity
\begin{equation}
\kappa=\frac12\left.\frac{\mathrm{d}f}{\mathrm{d}x}\right|_0
=\frac12\lim_{r\to r_h}\frac{\mathrm{d}A/\mathrm{d}r}{\sqrt{AB}},
\label{eq:horizon-observables}
\end{equation}
and the corresponding Hawking temperature is $T_H=\kappa/(2\pi)$.

\subsection{Timelike trajectories and proper time}

Along an inward radial geodesic the angular coordinates are constant, and the conserved energy per unit rest mass is $\mathcal E=A\,\mathrm{d}t/\mathrm{d}\tau$, where $\tau$ denotes proper time. The four velocity $u^\mu=\mathrm{d}x^\mu/\mathrm{d}\tau$ obeys $u^\mu u_\mu=-1$, so $B(\mathrm{d}r/\mathrm{d}\tau)^2=\mathcal E^2/A-1$. For inward motion this gives
\begin{equation}
\frac{\mathrm{d}r}{\mathrm{d}\tau}=-\frac{w}{\sqrt{AB}},
\label{eq:general-geodesic}
\end{equation}
where $w=\sqrt{\mathcal E^2-A}$. Along this orbit $\mathrm{d}t/\mathrm{d}\tau=\mathcal E/A$ and $\mathrm{d}z/\mathrm{d}\tau=-w/A$. Integrating from the initial point $(r_i,\tau_i,t_i)$ gives the proper time and the Killing time at radius $r$,
\begin{equation}
\begin{aligned}
\tau(r)-\tau_i &=-\int_{r_i}^{r}\frac{\sqrt{AB}}{\sqrt{\mathcal E^2-A}}\,\mathrm{d}\bar r,\qquad
t(r)-t_i =-\int_{r_i}^{r}\frac{\mathcal E\sqrt{B/A}}{\sqrt{\mathcal E^2-A}}\,\mathrm{d}\bar r,
\end{aligned}
\label{eq:trajectory-quadratures}
\end{equation}
where the metric functions are evaluated at $\bar r$. Release from rest at infinity gives $\mathcal E=1$. In the coordinate $x$ the infall equation is $\mathrm{d}x/\mathrm{d}\tau=-\sqrt{\mathcal E^2-f(x)}$.

\subsection{The Maxwell probe} \label{sec:probe-model}

The atom couples through its electric dipole to a minimally coupled Maxwell field with vanishing mean. In the RN example, a separate Abelian field carries the charge of the black hole and the atom is neutral under that field. In the SV example, the matter supporting the geometry is also held fixed. In both exteriors the geometry enters the transition through the Maxwell modes and the motion of the atom.

\section{Physical Maxwell modes} \label{sec:maxwell-verified}

\subsection{Radiative harmonics and the master equation}

In the $(t,z)$ coordinates of Eq.~\eqref{eq:general-quasiglobal}, the radial wave equation follows from the Maxwell action
\begin{equation}
S_{\mathrm M}=-\frac14\int\mathrm{d}^4x\,\sqrt{-g}\,F_{\mu\nu}F^{\mu\nu},
\label{eq:maxwell-action}
\end{equation}
where $F_{\mu\nu}=\partial_\mu\mathscr A_\nu-\partial_\nu\mathscr A_\mu$. Write $\mathrm{d}\Omega^2=\gamma_{\alpha\beta}\mathrm{d}\theta^\alpha\mathrm{d}\theta^\beta$, where $\gamma_{\alpha\beta}$ is the metric on the unit sphere, $D_\alpha$ its covariant derivative, and $\epsilon_{\alpha\beta}$ its area form with $\epsilon_{\theta\phi}=\sin\theta$. We normalize the scalar harmonics by $\int\mathrm{d}\Omega\,Y_{\ell m}^*Y_{\ell'm'}=\delta_{\ell\ell'}\delta_{mm'}$. Their gradient and its dual give the two vector harmonics
\begin{equation}
Y_\alpha^{\ell m}=\frac{D_\alpha Y_{\ell m}}{\sqrt{L_\ell}},
\qquad
X_\alpha^{\ell m}=\epsilon_\alpha{}^\beta Y_\beta^{\ell m},
\label{eq:vector-harmonics}
\end{equation}
where $L_\ell=\ell(\ell+1)$. Each has unit integrated norm. The magnetic harmonic is divergence free, $D^\alpha X_\alpha^{\ell m}=0$, and obeys $D_\alpha X_\beta^{\ell m}-D_\beta X_\alpha^{\ell m}=\sqrt{L_\ell}\,\epsilon_{\alpha\beta}Y_{\ell m}$. The radiative multipoles begin at $\ell=1$. The $\ell=0$ sector carries conserved charge.

For magnetic parity ($\mathrm M$), choose $\mathscr A_t=\mathscr A_z=0$ and $\mathscr A_\alpha=\psi(t,z)X_\alpha^{\ell m}$. The mixed components of the field are $F_{b\alpha}^{\mathrm M}=(\partial_b\psi)X_\alpha^{\ell m}$ for $b=t,z$. The angular components follow from the curl of the harmonic and take the form $F_{\alpha\beta}^{\mathrm M}=\sqrt{L_\ell}\,\psi\,\epsilon_{\alpha\beta}Y_{\ell m}$. Integration over the sphere gives the action for each real harmonic component,
\begin{equation}
S_{\ell m}^{\mathrm M}=\frac12\int\mathrm{d}t\,\mathrm{d}z
\left[(\partial_t\psi)^2-(\partial_z\psi)^2-V_\ell\psi^2\right],
\label{eq:reduced-action}
\end{equation}
where $V_\ell(z)=A(z)L_\ell/R(z)^2$. Electromagnetic duality gives the electric parity sector ($\mathrm E$). In a gauge with vanishing angular potential, its potential one-form is
\begin{equation}
\mathscr A^{\mathrm E}=\frac{Y_{\ell m}}{\sqrt{L_\ell}}
\left[(\partial_z\psi)\,\mathrm{d}t+(\partial_t\psi)\,\mathrm{d}z\right].
\label{eq:electric-potential}
\end{equation}
The mixed components are $F_{t\alpha}^{\mathrm E}=-(\partial_z\psi)Y_\alpha^{\ell m}$ and $F_{z\alpha}^{\mathrm E}=-(\partial_t\psi)Y_\alpha^{\ell m}$. Both parities satisfy the master equation
\begin{equation}
\left[-\partial_t^2+\partial_z^2-V_\ell(z)\right]\psi=0,
\label{eq:maxwell-master-equation}
\end{equation}
which gives $F_{zt}^{\mathrm E}=A\sqrt{L_\ell}\,\psi Y_{\ell m}/R^2$. The two parities encounter the same potential at each frequency and multipole.

\subsection{Physical normalization and scattering channels}

On a constant $t$ slice the canonical momentum is $\Pi^i=\sqrt{-g}F^{it}$. For magnetic parity, $\Pi^\alpha=\sin\theta\,\partial_t\psi\,X^\alpha$. For electric parity, $\Pi^z=-\sqrt{L_\ell}\sin\theta\,\psi Y_{\ell m}$ and $\mathscr A_z=\partial_t\psi\,Y_{\ell m}/\sqrt{L_\ell}$. Substitution into the Maxwell inner product gives the same normalization in both sectors,
\begin{equation}
\begin{aligned}
(\mathscr A_1,\mathscr A_2)
&=\mathrm{i}\int\mathrm{d}z\,\mathrm{d}\theta\,\mathrm{d}\phi\,
\left(\mathscr A_{1i}^*\Pi_2^i-\Pi_1^{i*}\mathscr A_{2i}\right) = \mathrm{i}\int\mathrm{d}z\,\psi_1^*\overleftrightarrow{\partial_t}\psi_2,
\end{aligned}
\label{eq:physical-inner-product}
\end{equation}
where $a\overleftrightarrow{\partial_t}b=a\,\partial_t b-(\partial_t a)b$. A mode of positive Killing frequency $\nu$ has the form $\psi_{\nu\ell}^{\lambda}(t,z)=\mathrm{e}^{-\mathrm{i}\nu t}p_{\nu\ell}^{\lambda}(z)/\sqrt{4\pi\nu}$. Its radial function satisfies
\begin{equation}
\frac{\mathrm{d}^2p_{\nu\ell}^{\lambda}}{\mathrm{d}z^2}
+\left[\nu^2-V_\ell(z)\right]p_{\nu\ell}^{\lambda}=0.
\label{eq:normalized-master-modes}
\end{equation}
The channels $\lambda=\mathrm{in},\mathrm{up}$ have unit incident amplitude from past null infinity and the past horizon, respectively. Their asymptotic forms are
\begin{align}
p_{\nu\ell}^{\mathrm{in}}&\sim \begin{cases} \mathcal T_{\nu\ell}^{\mathrm{in}}\mathrm{e}^{-\mathrm{i}\nu z}, &z\to-\infty,\\ \mathrm{e}^{-\mathrm{i}\nu z} +\mathcal R_{\nu\ell}^{\mathrm{in}}\mathrm{e}^{\mathrm{i}\nu z}, &z\to+\infty, \end{cases} \label{eq:in-modes}\\ p_{\nu\ell}^{\mathrm{up}}&\sim \begin{cases} \mathrm{e}^{\mathrm{i}\nu z} +\mathcal R_{\nu\ell}^{\mathrm{up}}\mathrm{e}^{-\mathrm{i}\nu z}, &z\to-\infty,\\ \mathcal T_{\nu\ell}^{\mathrm{up}}\mathrm{e}^{\mathrm{i}\nu z}, &z\to+\infty. \end{cases} \label{eq:up-modes}
\end{align}
The coefficients $\mathcal R^\lambda_{\nu\ell}$ and $\mathcal T^\lambda_{\nu\ell}$ are the reflection and transmission amplitudes. Conservation of the radial Wronskian gives $|\mathcal R^\lambda_{\nu\ell}|^2+|\mathcal T^\lambda_{\nu\ell}|^2=1$. With the mode normalization above, the inner product carries $\delta(\nu-\nu')$ for each channel, multipole, and parity.

\section{The electric field measured by the atom} \label{sec:freefall-electric}

\subsection{Parallel transport and electric field reconstruction}


We use a parallel transported tetrad along the geodesic of Eq.~\eqref{eq:general-geodesic}. The four velocity and the outward radial axis are
\begin{equation}
u=\frac{1}{A}\left(\mathcal E\partial_t-w\partial_z\right),
\qquad
e_{\hat r}=\frac{1}{A}\left(-w\partial_t+\mathcal E\partial_z\right).
\label{eq:infall-tetrad}
\end{equation}
The angular axes are $e_{\hat\theta}=R^{-1}\partial_\theta$ and $e_{\hat\phi}=(R\sin\theta)^{-1}\partial_\phi$. The field measured by the atom is $E_{\hat i}=e_{\hat i}^{\mu}F_{\mu\nu}u^\nu$. Its radial component is $E_{\hat r}^{\mathrm E}=\sqrt{L_\ell}\,\psi Y_{\ell m}/R^2$ for electric parity and vanishes for magnetic parity. Expressing the angular harmonics in the orthonormal frame of the unit sphere gives the transverse components
\begin{equation}
\begin{aligned}
E_{\hat a}^{\mathrm E}
&=\frac{\mathcal E\partial_z\psi-w\partial_t\psi}{AR}\,Y_{\hat a}^{\ell m},\qquad E_{\hat a}^{\mathrm M} =\frac{-\mathcal E\partial_t\psi+w\partial_z\psi}{AR}\,X_{\hat a}^{\ell m},
\end{aligned}
\label{eq:tangential-electric-reconstruction}
\end{equation}
where $\hat a=\hat\theta,\hat\phi$. A radial boost preserves the radial electric component and mixes the transverse electric and magnetic fields. In particular, a radial dipole couples only to electric parity, whereas a transverse dipole couples to both parities.

After factoring out the angular harmonics, $\sqrt{L_\ell}$ for the radial field, and $1/\sqrt{4\pi\nu}$ for all fields, the three mode amplitudes on the orbit are
\begin{equation}
\begin{aligned}
f_{\nu\ell,\parallel}^{\lambda}(\tau)&=\frac{p}{R^2}\mathrm{e}^{-\mathrm{i}\nu t(\tau)},\\
f_{\nu\ell,\perp\mathrm E}^{\lambda}(\tau)&=\frac{\mathcal E p_{,z}+\mathrm{i}\nu w p}{AR}\mathrm{e}^{-\mathrm{i}\nu t(\tau)},\\
f_{\nu\ell,\perp\mathrm M}^{\lambda}(\tau)&=\frac{w p_{,z}+\mathrm{i}\nu\mathcal E p}{AR}\mathrm{e}^{-\mathrm{i}\nu t(\tau)},
\end{aligned}
\label{eq:trajectory-electric-amplitudes}
\end{equation}
where $p=p^\lambda_{\nu\ell}(z(\tau))$ and $p_{,z}=\partial_z p^\lambda_{\nu\ell}$ on the orbit. The magnetic parity amplitude also satisfies $f^\lambda_{\nu\ell,\perp\mathrm M}=-R^{-1}\mathrm{d}[p\,\mathrm{e}^{-\mathrm{i}\nu t}]/\mathrm{d}\tau$.

\subsection{A resolved linear atomic transition}

Consider a resolved transition $|g\rangle\to|e\rangle$ with proper energy gap $\Omega>0$ and dipole magnitude $d$. In the interaction picture the dipole matrix element is $\langle e|\hat d^{\hat i}(\tau)|g\rangle=d^{\hat i}\mathrm{e}^{\mathrm{i}\Omega\tau}$. We prepare the dipole along $e_{\hat r}$ or along one transverse axis. In either orientation the interaction Hamiltonian is
\begin{equation}
H_I(\tau)=-\chi(\tau)\hat d^{\hat i}(\tau)\hat E_{\hat i}(x(\tau)),
\label{eq:dipole-interaction-connected}
\end{equation}
where $\chi$ is real, smooth, and compactly supported in the exterior. The atomic readout follows the interaction while the atom is still outside the horizon. The outgoing photon is registered later at future null infinity. Both preparations have the same $\Omega$, $d$, trajectory, and interaction profile. In comparisons between exteriors the clock on each reference geodesic sets the window at the same proper time before horizon crossing.

At the angular position of the atom, the scalar harmonics satisfy $\sum_m|Y_{\ell m}|^2=(2\ell+1)/(4\pi)$. The corresponding sum for either vector harmonic is
\begin{equation}
\sum_mY_{\hat a}^{\ell m}Y_{\hat b}^{\ell m*}
=\sum_mX_{\hat a}^{\ell m}X_{\hat b}^{\ell m*}
=\frac{2\ell+1}{8\pi}\delta_{\hat a\hat b}.
\label{eq:angular-addition-identities}
\end{equation}
The mixed sums $\sum_mY_{\ell m}Y_{\hat a}^{\ell m*}$ and $\sum_mY_{\ell m}X_{\hat a}^{\ell m*}$ both vanish. Summing the full multiplet removes interference between radial and transverse amplitudes and gives equal weights to the two transverse axes. For a linear dipole inclined by $\vartheta$ to $e_{\hat r}$,
\begin{equation}
\mathcal P(\vartheta)=\mathcal P_{\parallel}\cos^2\vartheta +\mathcal P_{\perp}\sin^2\vartheta, \label{eq:orientation-law-exact}
\end{equation}
where $\mathcal P_\perp$ is the probability for one transverse dipole of magnitude $d$. An unresolved isotropic multiplet gives a probability proportional to $\mathcal P_\parallel+2\mathcal P_\perp$.

\section{Joint detection of an excited atom and an outgoing photon} \label{sec:photon-coincidence}

\subsection{The outgoing photon measurement}

We prepare the atom and field in $|g,0_{\mathrm B}\rangle$, where $|0_{\mathrm B}\rangle$ is the Boulware vacuum. The ideal photon counter resolves a spherical multipole over the asymptotic sphere, sums its full magnetic multiplet, and accepts the two parities with equal efficiency.

For the real potential in Eq.~\eqref{eq:normalized-master-modes}, the mode with unit outgoing amplitude at infinity and vanishing ingoing component at the horizon has spatial function $p_{\nu\ell}^{\mathrm{out}}(z)=p_{\nu\ell}^{\mathrm{in}*}(z)$. The conjugation acts only on the spatial function, so the full mode is $\psi_{\nu\ell}^{\mathrm{out}}(t,z)=\mathrm{e}^{-\mathrm{i}\nu t}p_{\nu\ell}^{\mathrm{out}}(z)/\sqrt{4\pi\nu}$.
The scattering transformation mixes channels at fixed positive Killing frequency, so both bases define the same vacuum. The other future channel carries flux through the horizon. Factoring the horizon phase from the selected mode gives
\begin{equation}
p_{\nu\ell}^{\mathrm{out}}(x)=\mathcal T_{\nu\ell}^{\mathrm{in}*}\,\mathrm{e}^{\mathrm{i}\nu z}y_{\nu\ell}(x), \label{eq:outgoing-local-transfer}
\end{equation}
where $y_{\nu\ell}(0)=1$ fixes the local normalization and $\Gamma_{\nu\ell}=|\mathcal T_{\nu\ell}^{\mathrm{in}}|^2$ is the transmission probability. Equations~\eqref{eq:regular_factor_ode} and~\eqref{eq:outgoing-local-transfer} relate the local solution $y_{\nu\ell}$ to the mode of unit outgoing amplitude at infinity.

Let $\mathcal B=[\nu_-,\nu_+]\subset(0,\infty)$ be the accepted frequency band and $0\leq\epsilon(\nu)\leq1$ the photon detection efficiency. For fixed $\ell$, full acceptance in $m$, and equal efficiency in both parities, the measurement operator on the one photon subspace is
\begin{equation}
\Pi_{\mathcal B\ell}^{\mathrm{out}} =\sum_{\sigma=\mathrm E,\mathrm M}\sum_{m=-\ell}^{\ell} \int_{\mathcal B}\mathrm{d}\nu\,\epsilon(\nu) |1_{\nu\ell m\sigma}^{\mathrm{out}}\rangle \langle1_{\nu\ell m\sigma}^{\mathrm{out}}|. \label{eq:outgoing-photon-effect}
\end{equation}
For the trace below we extend this operator by zero on the other photon number sectors. At order $d^2$, every excited component of the final state contains one photon. The operator sums probabilities of orthogonal photon modes across the chosen band.

For a dipole prepared along axis $a$, the joint probability per atom is
\begin{equation}
\mathcal P_{a}^{\mathcal B\ell} =\operatorname{Tr}\!\left[ (|e\rangle\langle e|\otimes\Pi_{\mathcal B\ell}^{\mathrm{out}}) U_a\bigl(|g,0_{\mathrm B}\rangle\langle g,0_{\mathrm B}|\bigr) U_a^\dagger\right], \label{eq:coincidence-born-rule}
\end{equation}
where $U_a$ is the evolution generated in the interaction picture by Eq.~\eqref{eq:dipole-interaction-connected}. To first order in $d$ the amplitude is $\mathrm{i}d\int\mathrm{d}\tau\,\chi(\tau)\mathrm{e}^{\mathrm{i}\Omega\tau}\langle1^{\mathrm{out}}|E_a(\tau)|0_{\mathrm B}\rangle$. Complex conjugation puts the positive frequency mode inside the integral with atomic phase $\mathrm{e}^{-\mathrm{i}\Omega\tau}$ and preserves its squared modulus.

\subsection{Radial and transverse coincidence probabilities}

To isolate the transmission factor in the probability, we evaluate the amplitude $\widehat f_{\nu\ell,a}$ in Eq.~\eqref{eq:trajectory-electric-amplitudes} with $p=\mathrm{e}^{\mathrm{i}\nu z}y_{\nu\ell}$. Its integral along the trajectory is
\begin{equation}
\widehat{\mathcal I}_{\nu\ell,a}(\Omega)=\int\mathrm{d}\tau\,\chi(\tau)\mathrm{e}^{-\mathrm{i}\Omega\tau}\widehat f_{\nu\ell,a}(\tau). \label{eq:local-coincidence-integrals}
\end{equation}
For the photon selected at infinity, Eq.~\eqref{eq:outgoing-local-transfer} gives $\mathcal I_{\nu\ell,a}^{\mathrm{out}}=\mathcal T_{\nu\ell}^{\mathrm{in}*}\widehat{\mathcal I}_{\nu\ell,a}$.
At order $d^2$, the mode normalization and the angular sums in Eq.~\eqref{eq:angular-addition-identities} give
\begin{align}
\mathcal P_{\parallel}^{\mathcal B\ell} &=\frac{d^2(2\ell+1)L_\ell}{16\pi^2} \int_{\mathcal B}\frac{\mathrm{d}\nu}{\nu}\, \epsilon(\nu)\Gamma_{\nu\ell} |\widehat{\mathcal I}_{\nu\ell,\parallel}|^2, \label{eq:coincidence-radial-exact}\\
\mathcal P_{\perp}^{\mathcal B\ell} &=\frac{d^2(2\ell+1)}{32\pi^2} \int_{\mathcal B}\frac{\mathrm{d}\nu}{\nu}\, \epsilon(\nu)\Gamma_{\nu\ell} \sum_{\sigma=\mathrm E,\mathrm M} |\widehat{\mathcal I}_{\nu\ell,\perp\sigma}|^2. \label{eq:coincidence-transverse-exact}
\end{align}
Normalizing the coincidences by the number of atoms in each preparation gives the orientation ratio
\begin{equation}
Q_{\mathcal B\ell}^{\chi} =\frac{\mathcal P_{\parallel}^{\mathcal B\ell}} {\mathcal P_{\perp}^{\mathcal B\ell}}. \label{eq:finite-band-coincidence-contrast}
\end{equation}
For nonzero transverse counts we write $Q_{\nu\ell}^{\chi}$ for the corresponding ratio of frequency densities. The factor $\epsilon(\nu)\Gamma_{\nu\ell}$ cancels pointwise. Across a band it weights each orientation according to its own frequency dependence.

Appendix~\ref{app:inclusive} gives the atomic response summed over all photon outcomes and identifies the channel occupation numbers for the Boulware, Hartle--Hawking, and Unruh states.

\section{General response near the horizon} \label{sec:general-local-response}

\subsection{Local geometric data}

At a regular simple horizon, expand the lapse $f$ and the areal radius $R$ in the radial coordinate $x$ of Eq.~\eqref{eq:general-quasiglobal},
\begin{equation}
f(x)=kx+\frac{f_2}{2}x^2+\mathcal O(x^3),\qquad R(x)=R_0+r_1x+\mathcal O(x^2), \label{eq:general-taylor-data}
\end{equation}
where $k=2\kappa>0$, $f_2=f''(0)$, $R_0=R(0)$, and $r_1=R'(0)$. A prime denotes differentiation with respect to $x$, whose origin is the horizon and whose scale is fixed by the normalization of Killing time. We take the horizon limit at fixed $k>0$. Its temperature and area fix $k$ and $R_0$, respectively.

The coefficients $f_2$ and $r_1$ have a geometric interpretation. Let $h_{ab}$ be the metric on the two dimensional space orthogonal to the spheres, with line element $-f\,\mathrm{d}t^2+\mathrm{d}x^2/f$. Its Ricci scalar is $\mathcal R[h]=-f''$, and its wave operator acting on the areal radius gives $\Box_h R=\partial_x(fR')$. At the horizon, $\mathcal R[h]|_0=-f_2$ and $\Box_h R|_0=kr_1$. The same radial variation of $R$ appears in the Maxwell potential. Using the normalized Killing norm $F=-K^\mu K_\mu=f(x)$ as the radial variable gives $R(F)=R_0+(r_1/k)F+\mathcal O(F^2)$. The potential has the expansion
\begin{equation}
V_\ell(F)=\frac{L_\ell}{R_0^2}F\left[1-\frac{2r_1}{kR_0}F+\mathcal O(F^2)\right]. \label{eq:potential_in_redshift}
\end{equation}
Here, the slope of $R(F)$ at the horizon fixes the first relative correction to $V_\ell(F)$.

\subsection{The regular outgoing solution}

For an outgoing mode with unit amplitude at the horizon, write $p_{\nu\ell}(x)=\mathrm{e}^{\mathrm{i}\nu z(x)}y_{\nu\ell}(x)$, where $y_{\nu\ell}(0)=1$. The transmission amplitude in Eq.~\eqref{eq:outgoing-local-transfer} supplies the normalization appropriate to a photon detected at infinity. Using $\mathrm{d}z/\mathrm{d}x=1/f$ in the radial wave equation gives
\begin{equation}
fy''+(f'+2\mathrm{i}\nu)y'-U_\ell y=0, \label{eq:regular_factor_ode}
\end{equation}
where $y=y_{\nu\ell}$ and $U_\ell=L_\ell/R^2$.
Substituting $y=1+c_1x+c_2x^2+\mathcal O(x^3)$ and $U_\ell=U_0[1-2r_1x/R_0+\mathcal O(x^2)]$ gives $c_1=U_0/(k+2\mathrm{i}\nu)$ at the horizon, where $U_0=L_\ell/R_0^2$. At the next order we obtain
\begin{equation}
c_2=\frac{(U_0-f_2)c_1-2U_0r_1/R_0}{4(k+\mathrm{i}\nu)}. \label{eq:c1_c2_solutions}
\end{equation}
For fixed $\nu$ and $\ell$, $c_1$ depends only on $k$ and $R_0$. The radial variation of the sphere and the curvature of $h_{ab}$ first enter the regular mode through $c_2$.

\subsection{Electric amplitudes in atomic proper time}

Let $s=\tau_h-\tau$ be the proper time remaining before horizon crossing along the continued geodesic. The interaction takes place at $s>0$. Integrating $\mathrm{d}x/\mathrm{d}s=\sqrt{\mathcal E^2-f(x)}$ gives
\begin{equation}
x(s)=\mathcal E s-\frac{k}{4}s^2-\frac{\mathcal E f_2}{12}s^3+\mathcal O(s^4). \label{eq:quasiglobal_proper_time_series}
\end{equation}
Along the same trajectory, the outgoing coordinate $u=t-z$ obeys $\mathrm{d}u/\mathrm{d}s=-(\mathcal E+w)/f$, with $w$ and $f$ evaluated at $x(s)$. Integration near the horizon yields
\begin{equation}
u(s)=u_c-\frac{2}{k}\ln\frac{s}{s_0}+\frac{\mathcal E f_2}{k^2}s+\mathcal O(s^2), \label{eq:outgoing_proper_time_series}
\end{equation}
where $s_0>0$ fixes the reference phase and $u_c$ is an integration constant. Equation~\eqref{eq:outgoing_proper_time_series} agrees with the linear term in the outgoing phase of Pantig \emph{et al.} in Eqs.~(VII.5) and (VII.6) of Ref.~\cite{PantigWorldline2026}. Their coefficient $E F_2/F_1^2$ coincides with $\mathcal E f_2/k^2$ for $E=\mathcal E$, $F_1=k$ and $F_2=f_2$. The phase is common to both Maxwell parities and to the scalar mode considered in that work.

The radial electric amplitude also contains the varying radius of the symmetry spheres. With its constant factors removed, it reads
\begin{equation}
\frac{R_0^2}{R(s)^2}\mathrm{e}^{-\mathrm{i}\nu[u(s)-u_c]}y(s)=\left(\frac{s}{s_0}\right)^{2\mathrm{i}\nu/k}\left[1+a_\parallel s+\mathcal O(s^2)\right], \label{eq:local-radial-electric-coefficient}
\end{equation}
where $a_\parallel=\mathcal E(c_1-2r_1/R_0)-\mathrm{i}\nu\mathcal E f_2/k^2$.

For the transverse field, the numerators of both amplitudes in Eq.~\eqref{eq:trajectory-electric-amplitudes} contain $\mathrm{i}\nu(\mathcal E+w)y$ once the common phase is removed. The derivative of $y$ contributes $\mathcal E f y'$ to the electric numerator and $w f y'$ to the magnetic numerator. Their difference, $(\mathcal E-w)fy'$, is of order $s^2$. Factoring out the horizon phase and $2\mathrm{i}\nu/(kR_0s)$ gives the same first relative correction for both transverse parities,
\begin{equation}
a_\perp=\frac{\mathcal E U_0}{2\mathrm{i}\nu}-\frac{\mathcal E r_1}{R_0}-\frac{\mathcal E f_2}{2k}-\mathrm{i}\nu\frac{\mathcal E f_2}{k^2}, \label{eq:local_transverse_linear_coefficient}
\end{equation}
where the first term follows from $c_1(1+k/(2\mathrm{i}\nu))=U_0/(2\mathrm{i}\nu)$.
The radial electric amplitude has finite magnitude at the horizon, while the magnitude of either transverse amplitude grows as $1/s$ in the falling frame. The two dipole orientations sample the same outgoing phase with different powers of the remaining proper time.

\section{Atomic interaction of finite duration} \label{sec:finite-duration}

\subsection{Excitation at a resolved photon frequency} \label{sec:finite-gate-result}

Fix $\nu$ and $\ell$, sum over $m$, and count both physical parities with equal efficiency. The real interaction function $\chi(s)$ has compact support in $s_-\le s\le s_+$, where $s_\pm=s_c\pm T$ and $s_c>T>0$. The two probability densities share the transmission factor $|\mathcal T^{\mathrm{in}}_{\nu\ell}|^2$. Multiplication by the same photon efficiency $\epsilon(\nu)$ leaves their ratio unchanged wherever the transverse count density is nonzero.

With the angular factors and transmission included in the probability densities below, the local electric amplitudes take the form
\begin{align}
\mathcal E_{\parallel}(s) &=\frac{1}{R_0^2} \left(\frac{s}{s_0}\right)^{\mathrm{i}\beta} [1+a_{\parallel}s+r_{\parallel}(s)],\nonumber\\
\mathcal E_{\perp\sigma}(s) &=\frac{2\mathrm{i}\nu}{kR_0s} \left(\frac{s}{s_0}\right)^{\mathrm{i}\beta} [1+a_{\perp}s+r_{\perp\sigma}(s)], \label{eq:finite-gate-electric-expansion}
\end{align}
where $\beta=2\nu/k=\nu/\kappa$ and $\sigma=\mathrm E,\mathrm M$ labels the parity. The remainders may differ between parities. On the support of $\chi$, define $C_{\parallel}$ and $C_{\perp}$ by the bounds $|r_{\parallel}(s)|\leq C_{\parallel}s^2$ and $|r_{\perp\sigma}(s)|\leq C_{\perp}s^2$. The outgoing recurrence or bounds on its solution over this interval give these constants.

The excitation amplitude contains $\exp(-\mathrm{i}\Omega s)$ times the complex conjugate of the positive frequency electric mode, up to a constant phase. Taking the complex conjugate preserves the transition probability and gives the proper time moments
\begin{equation}
J_n(\Omega,\beta)=\int_{s_-}^{s_+}\mathrm{d}s\,\chi(s)\mathrm{e}^{\mathrm{i}\Omega s}\left(\frac{s}{s_0}\right)^{\mathrm{i}\beta}s^n, \label{eq:finite-gate-moments}
\end{equation}
where $n=-1,0,1$. Each moment includes the full atomic phase for any $\Omega T$. The reference scale $s_0$ contributes a common phase. At unit efficiency the joint probability densities for atomic excitation and photon detection are
\begin{align}
\frac{\mathrm{d}P_{\parallel}}{\mathrm{d}\nu} &=\mathcal C_{\nu\ell}\frac{L_\ell}{R_0^4} |J_0+a_{\parallel}J_1+\rho_{\parallel}|^2,\nonumber\\
\frac{\mathrm{d}P_{\perp}}{\mathrm{d}\nu} &=\mathcal C_{\nu\ell}\frac{4\nu^2}{k^2R_0^2} \frac12\sum_{\sigma=\mathrm E,\mathrm M} |J_{-1}+a_{\perp}J_0+\rho_{\perp\sigma}|^2, \label{eq:finite-gate-probabilities}
\end{align}
where the common normalization is $\mathcal C_{\nu\ell}=d^2(2\ell+1)|\mathcal T^{\mathrm{in}}_{\nu\ell}|^2/(16\pi^2\nu)$. To bound the complex amplitude remainders, write $B_n=\int_{s_-}^{s_+}|\chi(s)|s^n\,\mathrm{d}s$. The radial remainder obeys $|\rho_\parallel|\leq C_\parallel B_2$, while either transverse parity obeys $|\rho_{\perp\sigma}|\leq C_\perp B_1$. For the radial dipole, the absolute error in the squared modulus is bounded by $2|J_0+a_{\parallel}J_1|C_{\parallel}B_2+C_{\parallel}^2B_2^2$. The corresponding bound for either transverse parity follows with $J_{-1}+a_{\perp}J_0$ and $C_{\perp}B_1$. The bounds hold for all atomic phases across the interval.

At frequencies where $J_0J_{-1}\ne0$, the leading ratio is $Q_0=L_\ell k^2|\mu_t|^2/(4\nu^2R_0^2)$, where $\mu_t=J_0/J_{-1}$. Writing $\mu_r=J_1/J_0$ for the corresponding radial moment ratio, we obtain
\begin{equation}
Q_{\nu\ell}^{\chi}=Q_0\left[1+2\operatorname{Re}(a_\parallel\mu_r-a_\perp\mu_t)+\mathcal O(\varepsilon_{\mathrm{loc}}^2)\right], \label{eq:finite-gate-ratio}
\end{equation}
where $\varepsilon_{\mathrm{loc}}\ll1$ may be chosen so that $|a_{\parallel}\mu_r|+|a_{\perp}\mu_t|\leq\varepsilon_{\mathrm{loc}}$ and $\max(C_{\parallel}B_2/|J_0|,C_{\perp}B_1/|J_{-1}|)\leq\varepsilon_{\mathrm{loc}}^2$. In other words, these relative bounds specify the range in which the first order result follows from the exact probabilities.

\subsection{Geometric coefficients and the sampling limit} \label{sec:finite-gate-geometric-content}

Substituting the electric amplitudes into Eq.~\eqref{eq:finite-gate-ratio} gives the dependence on the two horizon derivatives,
\begin{equation}
\frac{Q_{\nu\ell}^\chi}{Q_0}=1+K_\chi+W_r r_1+W_f f_2+\mathcal O(\varepsilon_{\mathrm{loc}}^2), \label{eq:single-geometry-sensitivity}
\end{equation}
where $K_\chi=2\mathcal E\operatorname{Re}[c_1\mu_r-U_0\mu_t/(2\mathrm{i}\nu)]$ is independent of $r_1$ and $f_2$. The two real weights are
\begin{equation}
\begin{aligned}
W_r&=\frac{2\mathcal E}{R_0}\operatorname{Re}(\mu_t-2\mu_r),\\
W_f&=\frac{\mathcal E}{k}\operatorname{Re}\mu_t+\frac{2\nu\mathcal E}{k^2}\operatorname{Im}(\mu_r-\mu_t).
\end{aligned} \label{eq:single-geometry-sensitivity-weights}
\end{equation}
For known $k$, $R_0$, $\mathcal E$, field state and atomic preparation, one ratio measures $W_r r_1+W_f f_2$ to this order. The complex moments determine both weights and include the interference between different proper times along the trajectory.

Two frequencies or two choices of $\chi$ can distinguish $r_1$ and $f_2$ when their rows $(W_r,W_f)$ are linearly independent. The inverse of this matrix propagates the local truncation errors and counting uncertainties into the two coefficients. A finite frequency interval also introduces the spectral weights derived in Sec.~\ref{sec:finite-band-transmission}.

As the interaction narrows around $s_c$, the two moment ratios approach $\mu_r=\mu_t=s_c$ provided that the leading atomic Fourier integral is nonzero. Taking this sampling limit at fixed $s_c$ and subsequently expanding toward the horizon gives
\begin{equation}
Q_{\nu\ell}=\frac{L_\ell k^2s_c^2}{4\nu^2R_0^2}\left[1+2\mathcal E\left(\frac{kU_0}{k^2+4\nu^2}-\frac{r_1}{R_0}+\frac{f_2}{2k}\right)s_c+\mathcal O(s_c^2)\right]. \label{eq:single-geometry-instantaneous-ratio}
\end{equation}
Each instantaneous measurement accesses the same geometric combination $f_2/(2k)-r_1/R_0$ after the known mode contribution is subtracted. For an interaction of finite duration, $\mu_r$ and $\mu_t$ enter independently through Eq.~\eqref{eq:single-geometry-sensitivity-weights}.


\section{Transmission across a finite photon band} \label{sec:finite-band-transmission}

For an interaction $\chi(s)=\chi_0((s-s_c)/T)$, write $\alpha=T/s_c\in(0,1)$ and $\omega=\Omega T$. Changing variables to $v=(s-s_c)/T$ gives
\begin{align}
\mathcal M_n(\nu;\omega,\alpha) &=\int_{-1}^{1}\mathrm{d}v\,\chi_0(v) \mathrm{e}^{\mathrm{i}\omega v} (1+\alpha v)^{n+2\mathrm{i}\nu/k},\nonumber\\
J_n&=T s_c^n\mathrm{e}^{\mathrm{i}\Omega s_c} \left(\frac{s_c}{s_0}\right)^{2\mathrm{i}\nu/k} \mathcal M_n. \label{eq:dimensionless-full-gate-moments}
\end{align}
The dimensionless moments include the full atomic phase for any fixed $\omega$ and the logarithmic variation of the outgoing mode across the interaction.

For a given geometry $g$ and fixed multipole $\ell$, integrating the leading radial and transverse spectra over the accepted band $\mathcal B$ gives
\begin{equation}
\begin{aligned}
N_g&=\int_{\mathcal B}\frac{\mathrm{d}\nu}{\nu}\,\epsilon(\nu)\Gamma_{\nu\ell,g}|\mathcal M_0|^2,\\
D_g&=\int_{\mathcal B}\mathrm{d}\nu\,\nu\epsilon(\nu)\Gamma_{\nu\ell,g}|\mathcal M_{-1}|^2.
\end{aligned} \label{eq:finite-band-leading-moments}
\end{equation}
Interference between the leading and first regular terms of each amplitude gives the corrections
\begin{equation}
\begin{aligned}
N_g^{(1)}&=2\int_{\mathcal B}\frac{\mathrm{d}\nu}{\nu}\,\epsilon(\nu)\Gamma_{\nu\ell,g}\operatorname{Re}(a_{\parallel,g}\mathcal M_1\mathcal M_0^*),\\
D_g^{(1)}&=2\int_{\mathcal B}\mathrm{d}\nu\,\nu\epsilon(\nu)\Gamma_{\nu\ell,g}\operatorname{Re}(a_{\perp,g}\mathcal M_0\mathcal M_{-1}^*).
\end{aligned} \label{eq:finite-band-next-moments}
\end{equation}
On a compact band with uniform bounds on the local remainder, Eqs.~\eqref{eq:coincidence-radial-exact} and~\eqref{eq:coincidence-transverse-exact} give
\begin{align}
\mathcal P_{\parallel,g}^{\mathcal B\ell} &=\frac{d^2(2\ell+1)}{16\pi^2} \frac{L_\ell T^2}{R_0^4} [N_g+s_cN_g^{(1)}+\mathcal O(s_c^2)],\nonumber\\
\mathcal P_{\perp,g}^{\mathcal B\ell} &=\frac{d^2(2\ell+1)}{16\pi^2} \frac{4T^2}{k^2R_0^2s_c^2} [D_g+s_cD_g^{(1)}+\mathcal O(s_c^2)]. \label{eq:finite-band-count-expansion}
\end{align}
Taking the ratio at fixed $\alpha$, $\omega$, and $\mathcal B$, with $N_g,D_g>0$, gives
\begin{equation}
Q_{\mathcal B\ell,g}^\chi=B_gs_c^2+C_gs_c^3+\mathcal O(s_c^4), \label{eq:individual-band-coefficients}
\end{equation}
where $B_g=L_\ell k_g^2 N_g/(4R_{0,g}^2D_g)$ fixes the leading ratio. The first correction is $C_g=B_g(N_g^{(1)}/N_g-D_g^{(1)}/D_g)$.
The radial spectrum weights $\Gamma_{\nu\ell,g}$ with $|\mathcal M_0|^2/\nu$, and the transverse spectrum weights it with $\nu|\mathcal M_{-1}|^2$. A frequency independent attenuation cancels from $B_g$ and $C_g$. The spectral shape of the transmission enters both coefficients, while $r_1$ and $f_2$ enter the first correction through $a_{\parallel,g}$ and $a_{\perp,g}$.

For a finite interaction, the bandwidth dependence has a simple expression in terms of two resolved spectra. Let $q_g(\nu)$ be the resolved orientation ratio and let $p_g(\nu)=\mathrm{d}P_{\perp,g}/\mathrm{d}\nu$ be the transverse spectral density at unit efficiency. An efficiency profile $\epsilon(\nu)$ gives
\begin{equation}
 Q_{g}[\epsilon]= \frac{\int\mathrm{d}\nu\,\epsilon(\nu)p_g(\nu)q_g(\nu)}{\int\mathrm{d}\nu\,\epsilon(\nu)p_g(\nu)}.
 \label{eq:band-weighted-resolved}
\end{equation}
In other words, the transverse counts set the weights with which the counter averages the resolved ratios. Transmission cancels from $q_g$ and enters $p_g$. For an efficiency profile symmetric about $\nu_0$, let $\mu_2$ be its normalized second central moment and $\Delta\nu$ its full width. If the spectra are smooth and $p_g(\nu_0)>0$, expansion of Eq.~\eqref{eq:band-weighted-resolved} gives
\begin{equation}
 Q_{g}[\epsilon]=q_g(\nu_0)+
 \frac{\mu_2}{2}\left[q_g''+2q_g'(\ln p_g)'\right]_{\nu_0}
 +\mathcal O((\Delta\nu)^4),
 \label{eq:band-finite-gate-slope}
\end{equation}
where primes denote derivatives with respect to photon frequency. The first term in brackets measures the curvature of the resolved ratio. The second combines its slope with the variation of the detected transverse spectrum. Both terms apply at finite $\Omega \,T$.

\subsection{Common efficiency and common transmission weight} \label{sec:transmission-weighting}

Identical photon detectors with a common efficiency $\epsilon(\nu)$ give a weight $\epsilon(\nu)\Gamma_{\nu\ell,g}$ that depends on the exterior. To equalize the propagation factor at each frequency, one can attenuate each detected spectrum using its independently known transmission. On a compact band with positive transmission choose $0<\gamma\leq\inf_{g,\nu\in\mathcal B}\Gamma_{\nu\ell,g}$ and set
\begin{equation}
\epsilon_g^{\mathrm{cw}}(\nu)=\epsilon(\nu)\frac{\gamma}{\Gamma_{\nu\ell,g}}. \label{eq:common-weight-efficiency}
\end{equation}
With this choice $0\leq\epsilon_g^{\mathrm{cw}}\leq1$. The product $\epsilon_g^{\mathrm{cw}}\Gamma_{\nu\ell,g}=\gamma\epsilon$ now has the same magnitude and shape in both exteriors. Let $N_g^{\mathrm{cw}},D_g^{\mathrm{cw}}$ and their first corrections denote the integrals in Eqs.~\eqref{eq:finite-band-leading-moments} and~\eqref{eq:finite-band-next-moments} evaluated with $\Gamma_{\nu\ell,g}=1$. Multiplying these integrals by $\gamma$ gives the physical counts through Eq.~\eqref{eq:finite-band-count-expansion}. This common factor cancels from the ratio.

At matched $k,R_0,\ell$ and atomic settings, a common transmission weight gives the same $B_g$ for both geometries. The first difference in the ratios comes from $C_g$ through $r_1$ and $f_2$. With unit efficiency in both exteriors, the physical transmission spectra can already produce different $B_g$.

\subsection{Short interactions and narrow photon bands} \label{sec:bandwidth-limit}

For a short interaction with $\alpha\ll1$ and $(\nu_+/\kappa)\alpha\ll1$, the field varies slowly across the support of $\chi$. The common atomic Fourier factor cancels from the leading ratio whenever it is nonzero. The band ratio becomes
\begin{equation}
Q_{\mathrm{band}}^{g} =\frac{L_\ell k^2s_c^2}{4R_0^2}\frac{\mathfrak M_{-1}^{g}}{\mathfrak M_1^{g}} +\mathcal O(s_c^3)+s_c^2\,o_{\alpha\to0}(1), \label{eq:band-moment-leading}
\end{equation}
where $\mathfrak M_j^g=\int_{\mathcal B}\mathrm{d}\nu\,\epsilon(\nu)\nu^j\Gamma_{\nu\ell,g}$ is the $j$th transmission moment. The leading radial count samples the inverse frequency moment and the transverse count samples the first frequency moment. These moments can distinguish exteriors with equal $R_0$ and $\kappa$.

For an efficiency symmetric about $\nu_0$, let $\mu_j=\int_{\mathcal B}\mathrm{d}\nu\,\epsilon(\nu)(\nu-\nu_0)^j/\int_{\mathcal B}\mathrm{d}\nu\,\epsilon(\nu)$. Expanding the transmission about $\nu_0$ gives
\begin{equation}
\frac{\mathfrak M_{-1}^{g}}{\mathfrak M_1^{g}} =\frac{1}{\nu_0^2} \left[1+\frac{\mu_2}{\nu_0^2} -\frac{2\mu_2}{\nu_0} \left.\frac{\mathrm{d}\ln\Gamma_{\nu\ell,g}} {\mathrm{d}\nu}\right|_{\nu_0} +\mathcal O(w_\nu^4)\right], \label{eq:narrow-band-slope}
\end{equation}
where $w_\nu$ is the full bin width and $\Gamma_{\nu\ell,g}$ is positive and smooth across the bin. The terms containing its second derivative cancel. For uniform efficiency $\mu_2=w_\nu^2/12$, so the leading correction measures the logarithmic slope of the transmission together with the known term $\mu_2/\nu_0^2$.

\section{Applications to spherical black holes}\label{sec:applications}

The RN and SV families realize different radial geometries at the same horizon area and temperature. In both cases the radiative field is the independent Maxwell probe of Sec.~\ref{sec:probe-model}.

\subsection{Reissner--Nordstr\"om exterior} \label{sec:rn-application}

The RN lapse in the areal radius $R$ is
\begin{equation}
f_{\mathrm{RN}}(R)=1-\frac{2M_{\mathrm{RN}}}{R}+\frac{Q_{\mathrm e}^2}{R^2}
=\left(1-\frac{r_+}{R}\right)\left(1-\frac{r_-}{R}\right), \label{eq:rn-metric}
\end{equation}
where $M_{\mathrm{RN}}$ is the mass, $Q_{\mathrm e}$ is the background charge, and $r_\pm=M_{\mathrm{RN}}\pm\sqrt{M_{\mathrm{RN}}^2-Q_{\mathrm e}^2}$. We take $R_0=r_+$ at the nonextremal outer horizon and measure the radial coordinate from it by $x=R-R_0$. The parameter $\zeta_{\mathrm{RN}}=2\kappa_{\mathrm{RN}}R_0=1-r_-/R_0$ lies in the interval $0<\zeta_{\mathrm{RN}}\leq1$, with $k_{\mathrm{RN}}=\zeta_{\mathrm{RN}}/R_0$.

For charged black holes with a Yukawa gravitational potential, Ref.~\cite{AraujoFilho2024ChargedYukawa} studied null geodesics and vector perturbations. In the RN exterior the Maxwell potential reads
\begin{equation}
V_{\ell,\mathrm{RN}}(R)=\frac{L_\ell}{R^2}\left(1-\frac{R_0}{R}\right)\left(1-\frac{(1-\zeta_{\mathrm{RN}})R_0}{R}\right).
\end{equation}
Since $R=R_0+x$, we have $r_{1,\mathrm{RN}}=1$. The second derivative of the lapse at the horizon gives $f_{2,\mathrm{RN}}=(2-4\zeta_{\mathrm{RN}})/R_0^2$. The coefficients entering the finite duration probability are
\begin{align}
a_{\parallel,\mathrm{RN}}&=\mathcal E\left(c_{1,\mathrm{RN}}-\frac2{R_0}\right)-\mathrm{i}\nu\frac{\mathcal E(2-4\zeta_{\mathrm{RN}})}{\zeta_{\mathrm{RN}}^2},\nonumber\\ a_{\perp,\mathrm{RN}}&=\frac{\mathcal E U_0}{2\mathrm{i}\nu}-\frac{\mathcal E(1-\zeta_{\mathrm{RN}})}{\zeta_{\mathrm{RN}}R_0}-\mathrm{i}\nu\frac{\mathcal E(2-4\zeta_{\mathrm{RN}})}{\zeta_{\mathrm{RN}}^2}, \label{eq:rn-electric-coefficients}
\end{align}
where $c_{1,\mathrm{RN}}=U_0/(k_{\mathrm{RN}}+2\mathrm{i}\nu)$. The geometric term $f_2/(2k)-r_1/R_0$ in the instantaneous ratio is $(1-3\zeta_{\mathrm{RN}})/(\zeta_{\mathrm{RN}}R_0)$.

\subsection{Simpson--Visser black hole exterior} \label{sec:sv-application}

For the original SV family \cite{SimpsonVisser2019}, the lapse takes the form
\begin{equation}
f_{\mathrm{SV}}(r)=1-\frac{2M_{\mathrm{SV}}}{\sqrt{r^2+a^2}}, \label{eq:sv-metric}
\end{equation}
where $R(r)=\sqrt{r^2+a^2}$ is the areal radius. For $0\leq a<2M_{\mathrm{SV}}$ the outer horizon lies at $r_h=\sqrt{4M_{\mathrm{SV}}^2-a^2}$ and has areal radius $R_0=2M_{\mathrm{SV}}$. Its surface gravity fixes $\zeta_{\mathrm{SV}}=2\kappa_{\mathrm{SV}}R_0=r_h/R_0$, with $0<\zeta_{\mathrm{SV}}\leq1$ and $k_{\mathrm{SV}}=\zeta_{\mathrm{SV}}/R_0$.

Writing $x=r-r_h$ gives $R(x)^2=R_0^2+2\zeta_{\mathrm{SV}}R_0x+x^2$. The areal radius contributes $r_{1,\mathrm{SV}}=\zeta_{\mathrm{SV}}$ to the field reconstruction, while the lapse gives $f_{2,\mathrm{SV}}=(1-3\zeta_{\mathrm{SV}}^2)/R_0^2$. The potential for electromagnetic perturbations of this geometry \cite{SimpsonVisser2019,ChurilovaStuchlik2020} takes the form
\begin{equation}
V_{\ell,\mathrm{SV}}(r)=\frac{L_\ell}{r^2+a^2}\left(1-\frac{R_0}{\sqrt{r^2+a^2}}\right).
\end{equation}
The maximum of this potential locates the unstable circular photon orbit. Photon orbits have also been used to determine the shadow of a modified SV black hole in Verlinde's theory \cite{AraujoVerlindeSV}. For the original SV potential above, the electric coefficients are
\begin{align}
a_{\parallel,\mathrm{SV}}&=\mathcal E\left(c_{1,\mathrm{SV}}-\frac{2\zeta_{\mathrm{SV}}}{R_0}\right)-\mathrm{i}\nu\frac{\mathcal E(1-3\zeta_{\mathrm{SV}}^2)}{\zeta_{\mathrm{SV}}^2},\nonumber\\ a_{\perp,\mathrm{SV}}&=\frac{\mathcal E U_0}{2\mathrm{i}\nu}-\frac{\mathcal E(1-\zeta_{\mathrm{SV}}^2)}{2\zeta_{\mathrm{SV}}R_0}-\mathrm{i}\nu\frac{\mathcal E(1-3\zeta_{\mathrm{SV}}^2)}{\zeta_{\mathrm{SV}}^2}, \label{eq:sv-electric-coefficients}
\end{align}
where $c_{1,\mathrm{SV}}=U_0/(k_{\mathrm{SV}}+2\mathrm{i}\nu)$. The instantaneous geometric term becomes $(1-5\zeta_{\mathrm{SV}}^2)/(2\zeta_{\mathrm{SV}}R_0)$.

The SV exterior gives a direct comparison with the local mode calculation of Ref.~\cite{PantigWorldline2026}. Its parameter $h=a^2/R_0^2$ equals $1-\zeta_{\mathrm{SV}}^2$. At $h=2/3$, their linear trajectory phase vanishes because $f_2=0$. The Maxwell ratio still contains $-r_1/R_0=-1/(\sqrt{3}R_0)$ from the variation of the areal radius. Including the known mode term in Eq.~\eqref{eq:single-geometry-instantaneous-ratio}, the complete relative slope is $2\mathcal E k[U_0/(k^2+4\nu^2)-1]$. For $\ell=1$ it changes sign at $\nu R_0=\sqrt{5/12}$.

\section{Comparison at equal horizon area and temperature}\label{sec:numerical-results}

\subsection{Matching the horizon data}

\label{sec:matched_families}

Matching $R_0$ and $\kappa$ gives both exteriors the same $\zeta=2\kappa R_0$, with $0<\zeta\leq1$. Their asymptotic masses are
\begin{equation}
M_{\mathrm{RN}}=R_0\left(1-\frac{\zeta}{2}\right), \qquad M_{\mathrm{SV}}=\frac{R_0}{2}. \label{eq:comparison-parameters}
\end{equation}
The RN charge satisfies $Q_{\mathrm e}^2=R_0^2(1-\zeta)$ and the inner horizon is at $r_-=R_0(1-\zeta)$. In the SV exterior the outer horizon lies at $r_h=\zeta R_0$, which fixes $a^2=R_0^2(1-\zeta^2)$. The masses differ for $\zeta<1$. At $\zeta=1$ both metrics reduce to Schwarzschild. The remaining local coefficients are
\begin{equation}
\begin{array}{c|cc} &r_1&R_0^2f_2\\ \hline \mathrm{RN}&1&2-4\zeta\\[1mm] \mathrm{SV}&\zeta&1-3\zeta^2 \end{array} \label{eq:application-taylor-table}
\end{equation}
For the matched RN and SV exteriors, the local ratio gives a simple test of what the atom can distinguish. Substituting Eq.~\eqref{eq:application-taylor-table} into Eq.~\eqref{eq:single-geometry-instantaneous-ratio} gives
\begin{equation}
 \frac{Q_{\mathrm{RN}}-Q_{\mathrm{SV}}}{Q_0}
 =\mathcal E\frac{s_c}{R_0}\frac{(1-\zeta)(1-5\zeta)}{\zeta}
 +\mathcal O\bigl((s_c/R_0)^2\bigr).
 \label{eq:matched-instantaneous-difference}
\end{equation}
The coefficient linear in $s_c$ changes sign at $\zeta=1/5$. At this value the two metrics have the same instantaneous ratio through its first regular correction for every resolved frequency and multipole. Their horizon derivatives differ, with $(r_1,R_0f_2/k)=(1,6)$ for RN and $(1/5,22/5)$ for SV. At $\zeta=1$ the entire exterior geometry coincides.

Equation~(VII.16) of Ref.~\cite{PantigWorldline2026} places the zero of the linear term in the SV outgoing phase at $a^2/R_0^2=2/3$, or $\zeta=1/\sqrt{3}$ in our notation. At $\zeta=1/5$ both outgoing phases have nonzero linear terms. The count ratios agree through first relative order because the combination $f_2/(2k)-r_1/R_0$ takes the same value in the two exteriors.

The distinction at $\zeta=1/5$ has a simple curvature interpretation. The four dimensional Ricci scalar of the warped metric is $\mathcal R^{(4)}=-f''+2[1-f(R')^2]/R^2-4(fR')'/R$. At the horizon this gives
\begin{equation}
 R_0^2\mathcal R_H^{(4)}=2-R_0^2 f_2-4 k R_0 r_1 .
 \label{eq:horizon-ricci}
\end{equation}
Equation~\eqref{eq:application-taylor-table} gives $R_0^2\mathcal R_H^{(4)}=0$ for RN and $1-\zeta^2$ for SV. Notice that at the instantaneous degeneracy the two values are $0$ and $24/25$.

\subsection{Separation by two resolved photon frequencies}\label{sec:reference-settings}
We express lengths and times in units of $R_0$. In the broad band calculation of Sec.~\ref{sec:band-results}, an atom released from rest at infinity has $\mathcal E=1$. The counter selects the $\ell=1$ multipole over $\nu R_0\in[0.45,1]$ with unit efficiency, $\epsilon(\nu)=1$. For a window centered at $s_c/R_0=0.05$ with half width $T/R_0=0.02$, the interaction profile is
\begin{equation}
\chi(s)=
\begin{cases}
\exp[-1/(1-v^2)], & |v|<1,\\
0, & |v|\geq1,
\end{cases} \label{eq:numerical-protocol}
\end{equation}
where $v=(s-s_c)/T$. The fractional half width is $\alpha=T/s_c=0.4$. Scanning $\Omega R_0$ from zero to 150 varies $\Omega T$ from zero to three. The zero gap endpoint denotes a continuous limit of the response. The reference transition has $\Omega R_0=100$ and $\Omega T=2$. For the common transmission weight of Eq.~\eqref{eq:common-weight-efficiency} we use $\gamma=0.01$. The smallest transmission found in a numerical scan of the stated bands and geometries was approximately $0.161$.

For the local measurement we reduce $s_c/R_0$ at fixed $T/s_c$ and resolve individual photon frequencies. We write the two unknown horizon coefficients as $\boldsymbol g=(r_1,R_0 f_2/k)^{\mathsf T}$ and extract the geometric part of the count ratio through $Y=[R_0/(\mathcal E s_c)](Q_{\nu\ell}^{\chi}/Q_0-1-K_\chi)$. For a fixed interaction shape, $\alpha=T/s_c$, and $\omega=\Omega T$, Eq.~\eqref{eq:single-geometry-sensitivity} gives $Y=\boldsymbol w\boldsymbol g+\mathcal O(s_c/R_0)$, where the row $\boldsymbol w$ has entries $R_0W_r/(\mathcal E s_c)$ and $kW_f/(\mathcal E s_c)$.

At $\zeta=1/5$, we use the smooth interaction in Eq.~\eqref{eq:numerical-protocol} with $\alpha=0.4$ and $\omega=2$. The two resolved frequencies $\nu R_0=0.50$ and $0.60$ give
\begin{equation}
 \begin{pmatrix}Y_{0.50}\\Y_{0.60}\end{pmatrix}
 =
 \begin{pmatrix}-2.604559 & 0.630754\\-3.420215 & -0.813134\end{pmatrix}
 \boldsymbol g+\mathcal O(s_c/R_0).
 \label{eq:two-frequency-horizon-data}
\end{equation}
The matrix has determinant $4.27517$ and a spectral condition number of $4.34$ in the stated dimensionless variables. The corresponding RN minus SV differences in $Y$ approach $-1.07444$ and $-4.03719$. The two frequencies separate the geometric coefficients that give identical instantaneous ratios at this order.

Varying the multipole changes $K_\chi$, and varying the infall energy rescales the two geometric weights together. Changing the photon frequency changes their relative magnitude. The separation also holds at fixed physical gap $\Omega R_0=100$. As $\bar s=s_c/R_0$ decreases at fixed $\alpha$, $\omega=\Omega\, T$ tends to zero. For $\nu R_0=0.50$ and $1.00$, the limiting matrix then has determinant $3.106$.

To recover the horizon coefficients at fixed gap, we calculate the full probabilities at each of two window centers. With $W(\bar s)$ the matrix of moment weights at the actual $\Omega T$, the estimate is $\widehat{\boldsymbol g}(\bar s)=W(\bar s)^{-1}\boldsymbol Y(\bar s)$. In each analytic exterior its leading finite distance bias is linear in $\bar s$. The combination $2\widehat{\boldsymbol g}(\bar s/2)-\widehat{\boldsymbol g}(\bar s)$ cancels this term. Table~\ref{tab:ricci-recovery} reports the estimated coefficients and the curvature obtained from Eq.~\eqref{eq:horizon-ricci}. The calculation uses numerical mean probabilities. A counting error in $Q/Q_0$ enters $Y$ multiplied by $1/(\mathcal E\bar s)$.

\begin{table}[htbp]
\caption{Reconstruction at fixed atomic gap $\Omega R_0=100$, with $\alpha=0.4$, $\zeta=1/5$, and photon frequencies $\nu R_0=0.50$ and $1.00$. The estimates use the full mode integrals at the indicated pair of window centers, normalized by $R_0$. The exact curvature values follow from the metrics.}
\label{tab:ricci-recovery}
\begin{ruledtabular}
\begin{tabular}{lccrr}
Exterior & Window centers & Estimated $(r_1,R_0f_2/k)$ & Estimated $R_0^2\mathcal R_H^{(4)}$ & Exact $R_0^2\mathcal R_H^{(4)}$\\
RN & $0.002,\ 0.001$ & $(1.00204,6.00480)$ & $-0.002594$ & $0$\\
SV & $0.002,\ 0.001$ & $(0.20168,4.40390)$ & $0.957876$ & $0.960000$\\
RN & $0.0004,\ 0.0002$ & $(1.00008,6.00019)$ & $-0.000102$ & $0$\\
SV & $0.0004,\ 0.0002$ & $(0.20007,4.40015)$ & $0.959918$ & $0.960000$\\
\end{tabular}
\end{ruledtabular}
\end{table}

The same inversion applies to two finite photon intervals if the transverse photons are recorded with their frequencies. Appendix~\ref{app:tagged-bins} gives the corresponding count weights and an explicit example using identical detector bands in both exteriors.

\subsection{Transmission and photon counts at infinity}\label{sec:band-results}

\begin{figure}[htbp]
\centering
\includegraphics[width=0.62\linewidth]{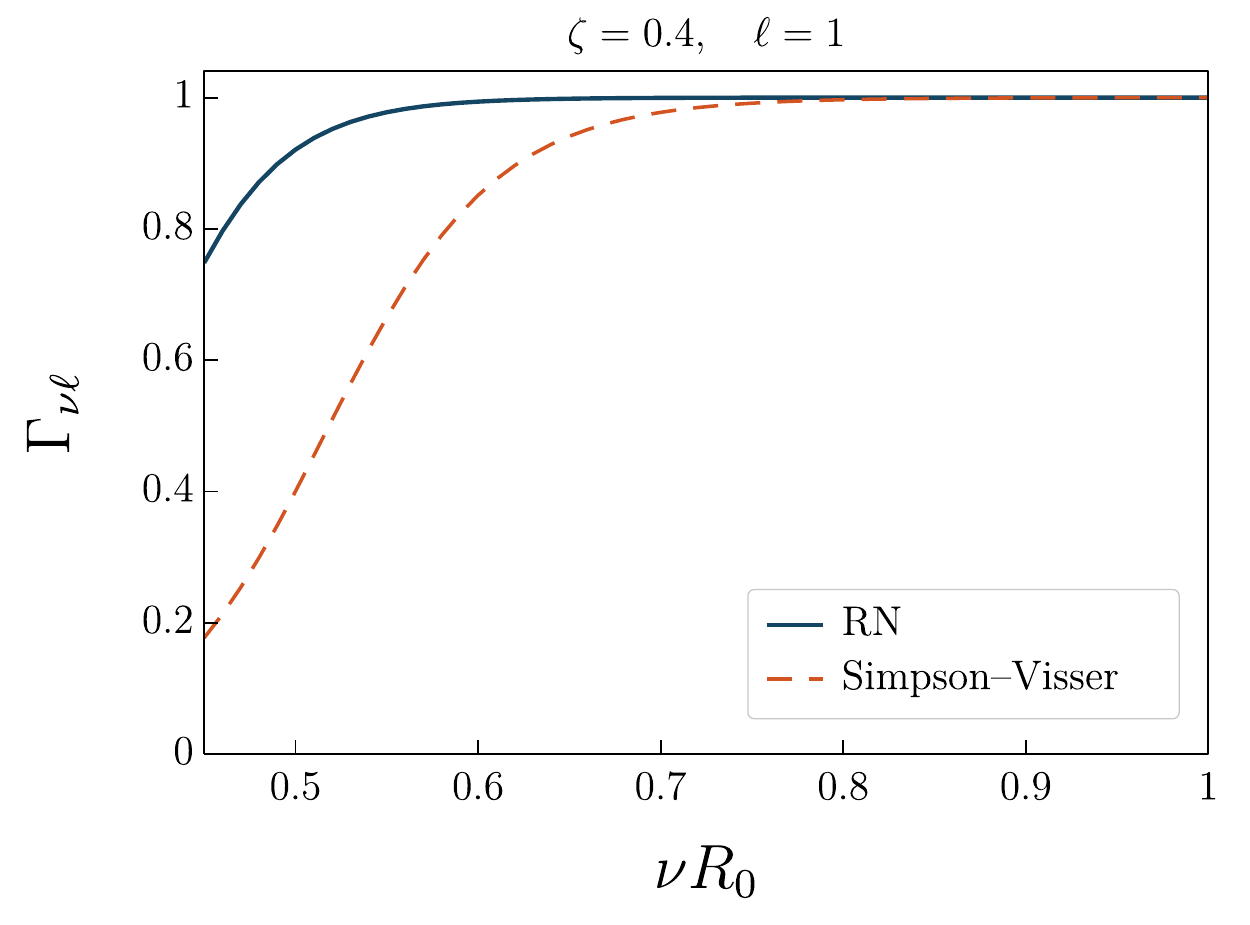}
\caption{Maxwell transmission probability for $\ell=1$ in the RN and SV exteriors at $\zeta=0.4$. }
\label{fig:transmission}
\end{figure}

Analytic bounds on electromagnetic transmission have been obtained for a Lorentzian non-commutative black hole \cite{AraujoNoncommutativeEmission} and compared with semiclassical estimates of the transmission probability in a static bumblebee exterior \cite{HeidariAraujoRadiative}. For the matched RN and SV exteriors, we integrate the Maxwell radial equation at each photon frequency. At $\zeta=0.4$, the RN exterior transmits a larger fraction of the lower frequency modes than the SV exterior. Both transmission probabilities approach unity toward the top of the band (Fig.~\ref{fig:transmission}). This difference changes the relative contribution of each frequency before the ratio of counts is formed.

\begin{figure}[htbp]
\centering
\begin{minipage}[t]{0.48\linewidth}\centering\includegraphics[width=\linewidth]{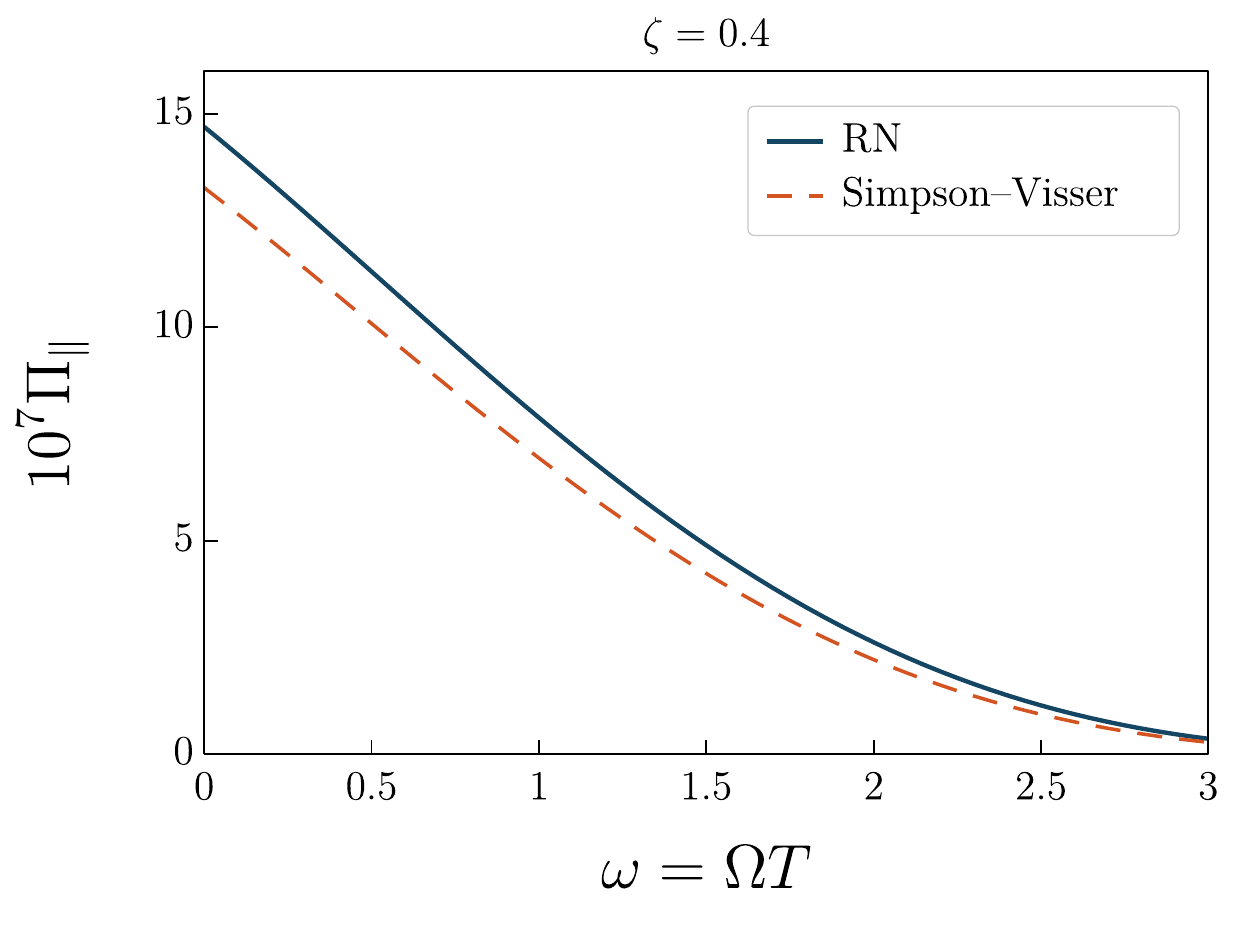}\end{minipage}\hfill\begin{minipage}[t]{0.48\linewidth}\centering\includegraphics[width=\linewidth]{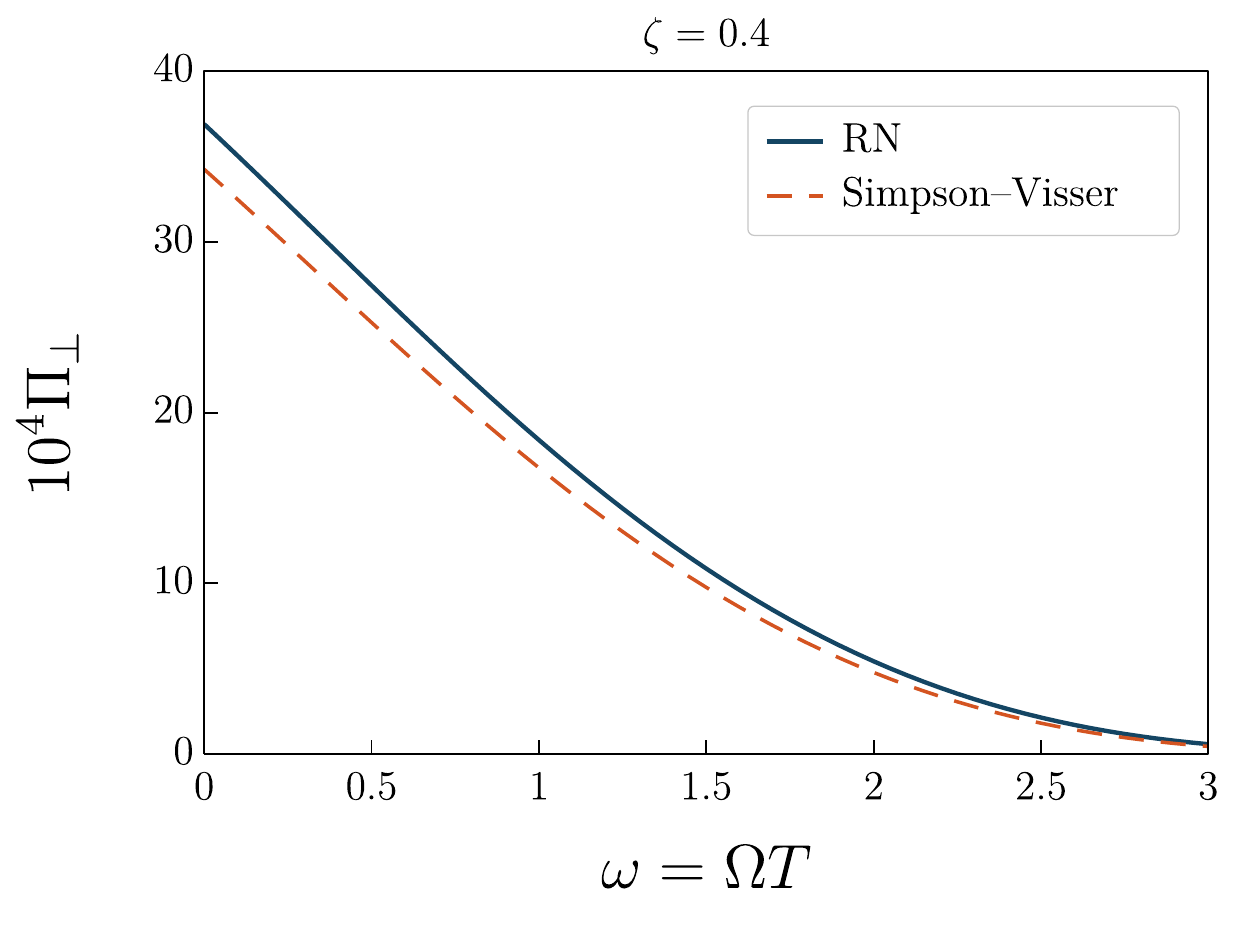}\end{minipage}
\caption{Coincidence coefficients $\Pi_a$ for a radial dipole (left) and one transverse dipole (right), at $\zeta=0.4$ and unit detection efficiency. The photon band is $\nu R_0\in[0.45,1]$.}
\label{fig:absolute-response}
\end{figure}

Let $\Pi_a=R_0^2\mathcal P_a/d^2$, so the excitation and photon detection probability per atom is $(d/R_0)^2\Pi_a$. Both coefficients decrease as the gap increases (Fig.~\ref{fig:absolute-response}). At $\Omega R_0=100$, the transverse coincidence is about $2.1\times10^3$ times more probable than the radial coincidence in either geometry. The enhancement follows from the $1/s$ dependence of the outgoing transverse field measured in the falling frame.

\subsection{A change of ordering with detector bandwidth}

\begin{figure}[htbp]
\centering
\includegraphics[width=0.62\linewidth]{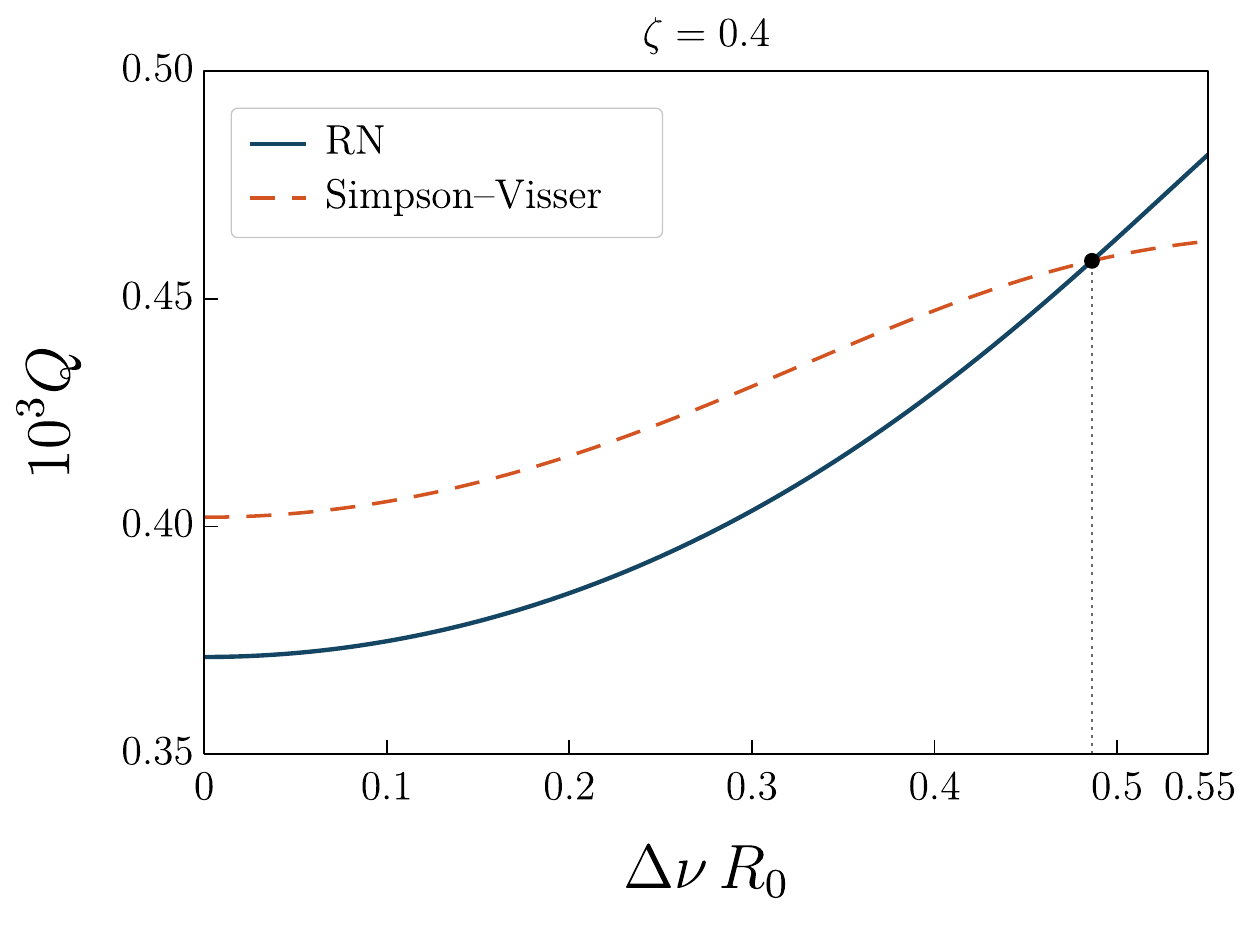}
\caption{Ratio of radial to transverse coincidence probabilities for a photon counter of unit efficiency in a band centered at $\nu_0 R_0 = 0.725$. The solid and dashed curves describe the RN and SV exteriors at $\zeta = 0.4$ and $\Omega R_0=100$. The black point marks equal ratios at $\Delta\nu R_0=0.48625$.}
\label{fig:common-bandwidth}
\end{figure}

Figure~\ref{fig:common-bandwidth} varies only the bandwidth of a counter with unit efficiency, centered at $\nu_0 R_0=0.725$ in both exteriors. At $\zeta=0.4$ and $\Omega R_0=100$, the full interval $\nu R_0\in[0.45,1]$ gives $Q_{\mathrm{RN}}=4.81748\times10^{-4}$ and $Q_{\mathrm{SV}}=4.62685\times10^{-4}$. Narrowing the interval to $[0.55,0.90]$ gives $4.15520\times10^{-4}$ and $4.39297\times10^{-4}$, respectively. The RN ratio is $4.12\%$ above the SV ratio in the broader interval and $5.41\%$ below it in the narrower interval. The curves cross at $\Delta\nu R_0=0.48625$. For $\Omega R_0=80$ and $120$, the crossings occur at $0.48652$ and $0.49065$, respectively.

At all 3001 frequencies sampled in the broad interval the resolved RN ratio lies $7.5$ to $8.0\%$ below the SV ratio. Both resolved ratios are largest at low frequencies, and the lower half of the band contributes $62.1\%$ of the transverse coincidences in RN and $54.0\%$ in SV. To quantify this effect, let $w_g=p_g/\int_{\mathcal B}p_g\,\mathrm{d}\nu$ be the normalized transverse spectrum at unit efficiency. Equation~\eqref{eq:band-weighted-resolved} gives the difference between the two band ratios as
\begin{equation*}
\Delta Q=\int_{\mathcal B}\bigl(\overline w\,\Delta q+\overline q\,\Delta w\bigr)\,\mathrm{d}\nu,
\end{equation*}
where $\Delta X=X_{\mathrm{RN}}-X_{\mathrm{SV}}$ and $\overline X=(X_{\mathrm{RN}}+X_{\mathrm{SV}})/2$. In units of the SV band ratio the two terms give $-8.09\%$ and $+12.21\%$ in the broad band. In the narrower band they give $-7.71\%$ and $+2.30\%$. The frequency distribution of the transverse coincidences accounts for the change of sign.

The crossing in Fig.~\ref{fig:common-bandwidth} also survives a shared angular offset of the dipoles. Suppose the two orthogonal preparations are rotated by the same angle $\delta$ in the plane of the radial and transverse axes. Equation~\eqref{eq:orientation-law-exact} gives the observed ratio $Q_\delta=(Q+\tan^2\delta)/(1+Q\tan^2\delta)$, where $Q$ is the ratio for exact alignment. For $|\delta|<\pi/4$ this function increases with $Q$. A common offset in the two exteriors preserves their ordering and the crossing bandwidth. Near the horizon, where $Q$ tends to zero, the observed ratio approaches $\tan^2\delta$.

\begin{figure}[htbp]
\centering
\begin{minipage}[t]{0.48\linewidth}\centering\includegraphics[width=\linewidth]{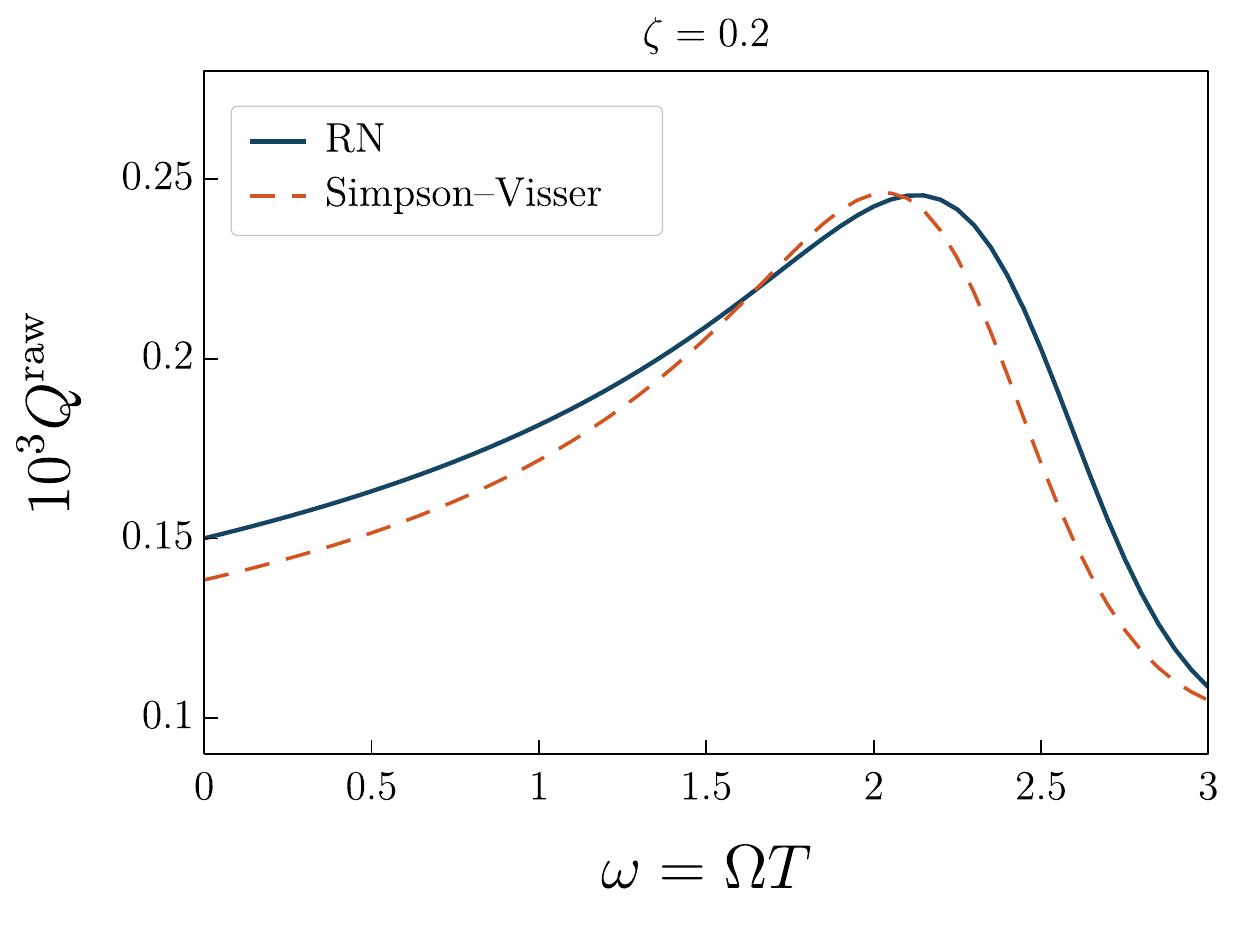}\end{minipage}\hfill\begin{minipage}[t]{0.48\linewidth}\centering\includegraphics[width=\linewidth]{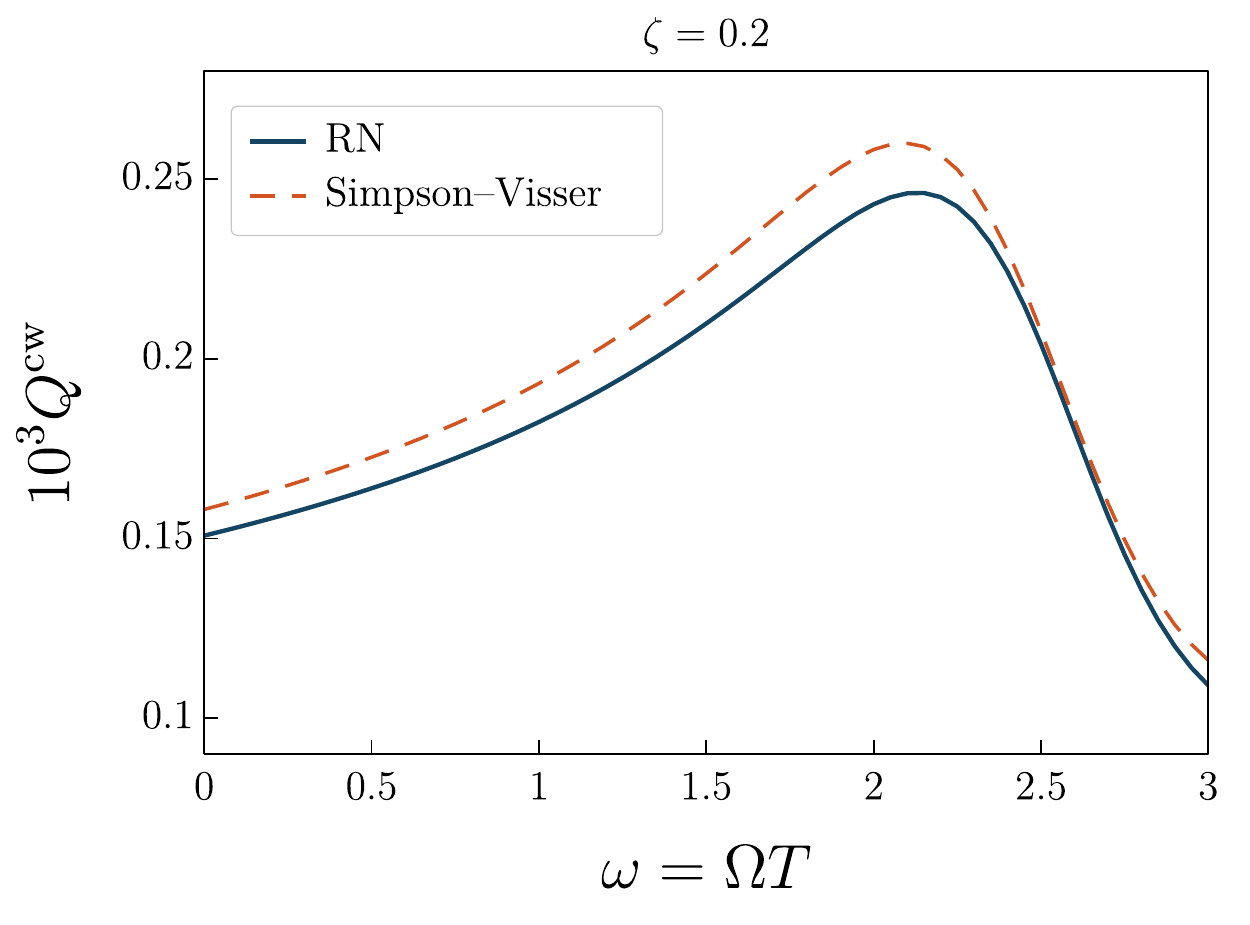}\end{minipage}\\[1ex]
\begin{minipage}[t]{0.48\linewidth}\centering\includegraphics[width=\linewidth]{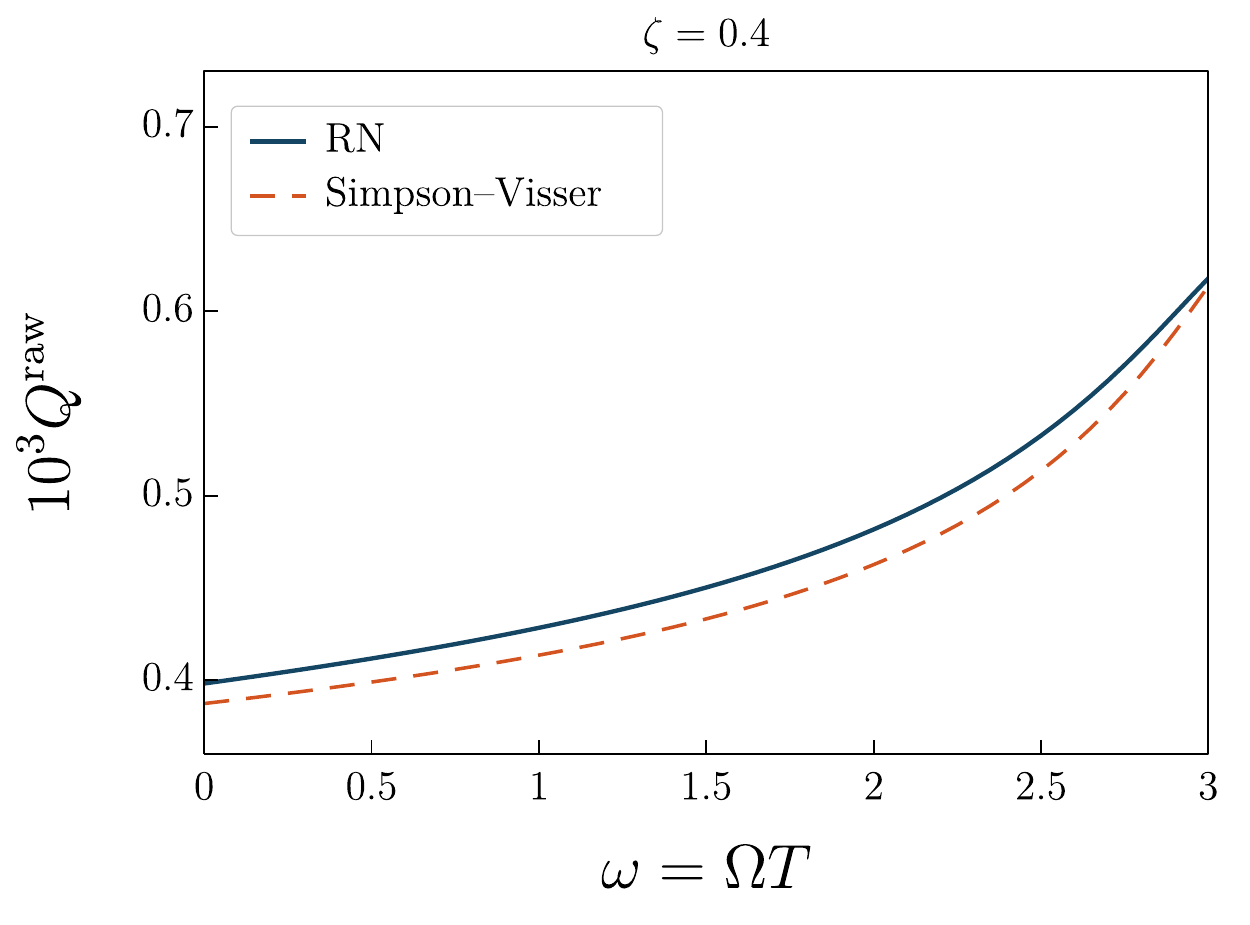}\end{minipage}\hfill\begin{minipage}[t]{0.48\linewidth}\centering\includegraphics[width=\linewidth]{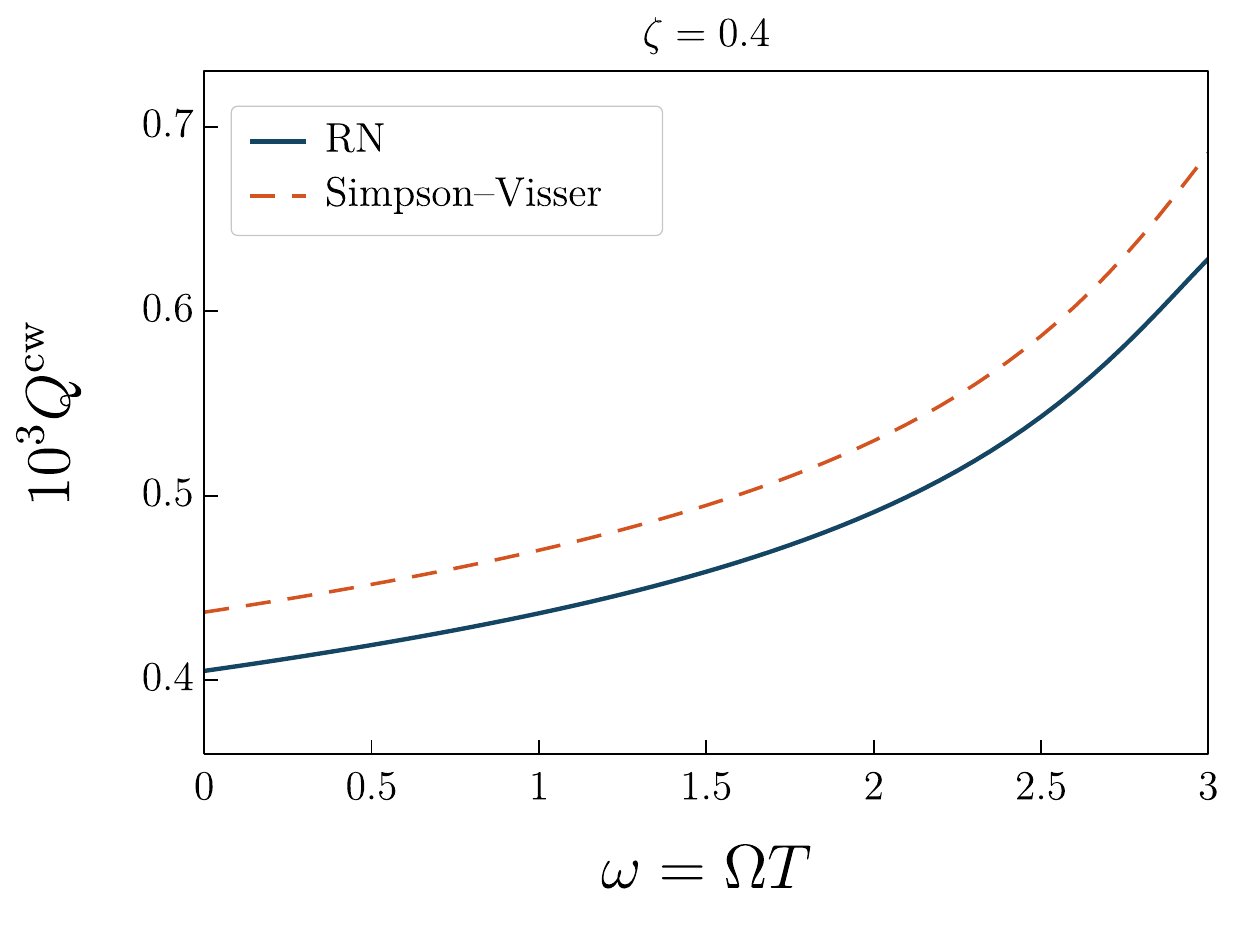}\end{minipage}
\caption{Ratio of radial to transverse counts as a function of atomic gap. The upper row has $\zeta=0.2$ and the lower row $\zeta=0.4$.  The photon interval is $\nu R_0\in[0.45,1]$.}
\label{fig:orientation-ratios}
\end{figure}

Figure~\ref{fig:orientation-ratios} gives the gap dependence for the full band. With the auxiliary transmission weight of Eq.~\eqref{eq:common-weight-efficiency}, the two geometries have identical net spectral attenuation. At $\zeta=0.2$ the unit efficiency curves cross twice in the displayed gap interval, near $\Omega T=1.64$ and $2.09$. With equal transmission weights the SV ratio is larger at every plotted gap for both values of $\zeta$. At $\zeta=0.4$ and $\Omega T=2$, this choice gives $Q_{\mathrm{RN}}=4.91097\times10^{-4}$ and $Q_{\mathrm{SV}}=5.29779\times10^{-4}$. This second comparison uses a different efficiency for each geometry and isolates the part of the ordering that survives equal propagation weights. The common counter in Fig.~\ref{fig:common-bandwidth} gives a reversal with unit efficiency on each selected band.

\subsection{Approach to the horizon}

\begin{figure}[htbp]
\centering
\begin{minipage}[t]{0.48\linewidth}\centering\includegraphics[width=\linewidth]{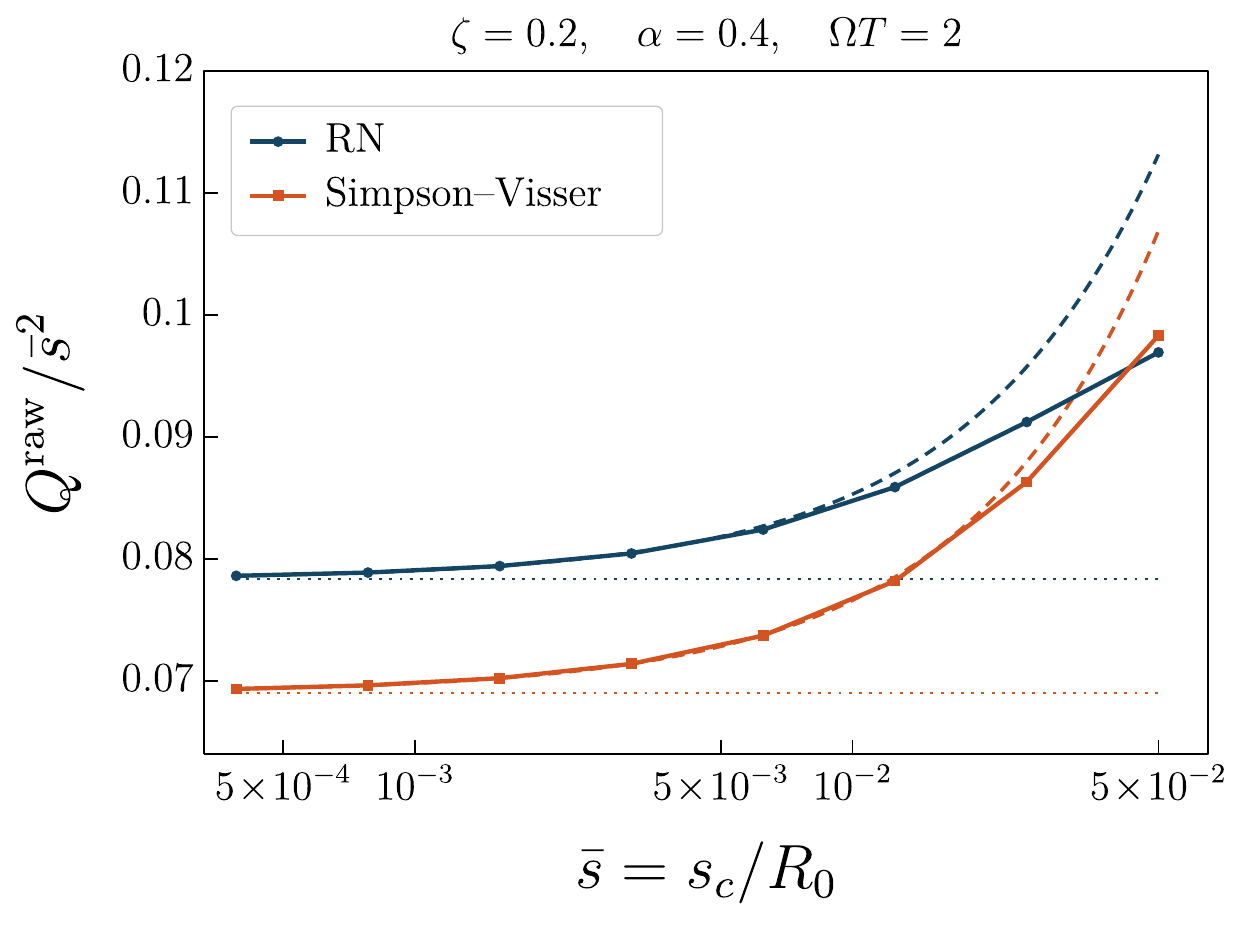}\end{minipage}\hfill\begin{minipage}[t]{0.48\linewidth}\centering\includegraphics[width=\linewidth]{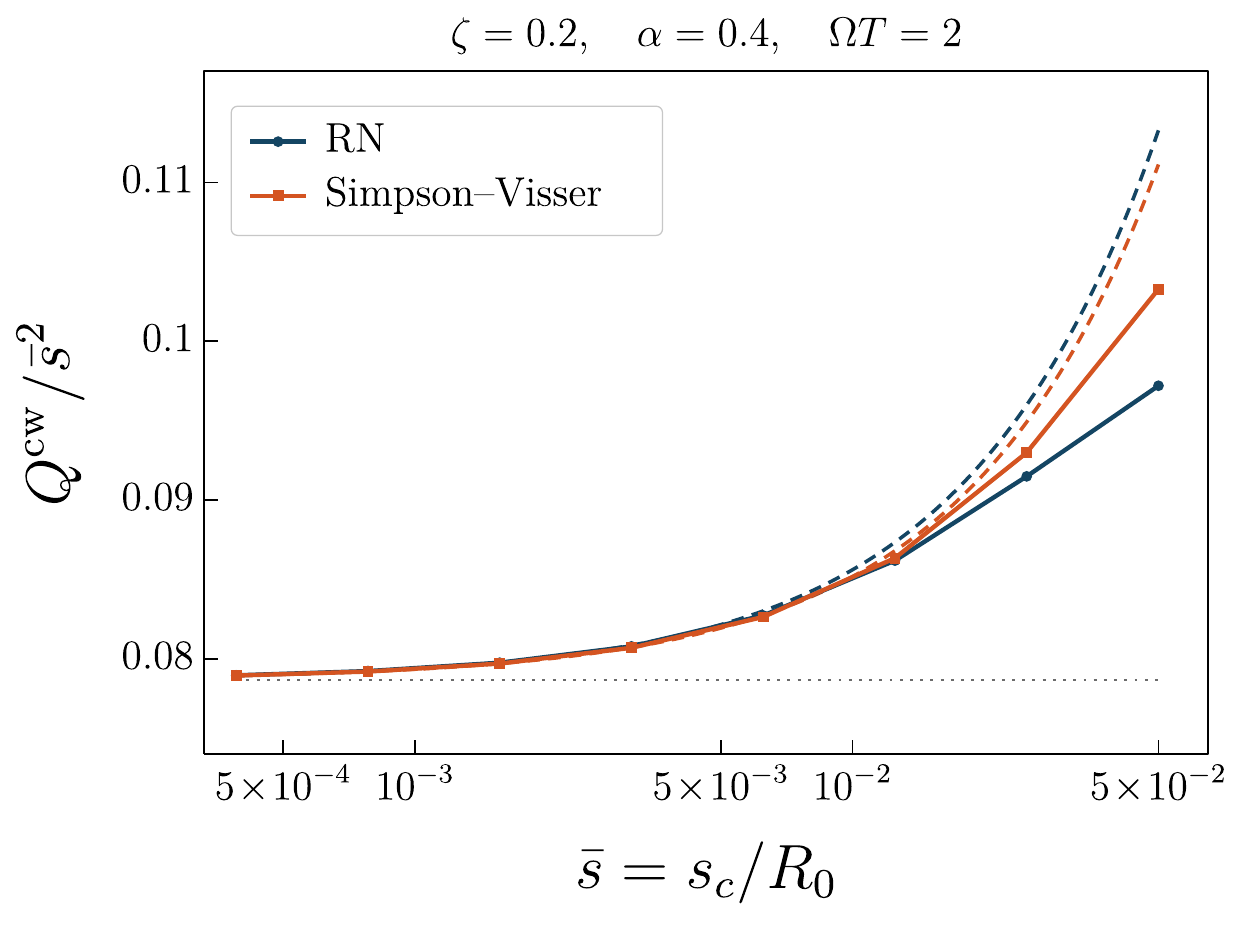}\end{minipage}\\[1ex]
\begin{minipage}[t]{0.48\linewidth}\centering\includegraphics[width=\linewidth]{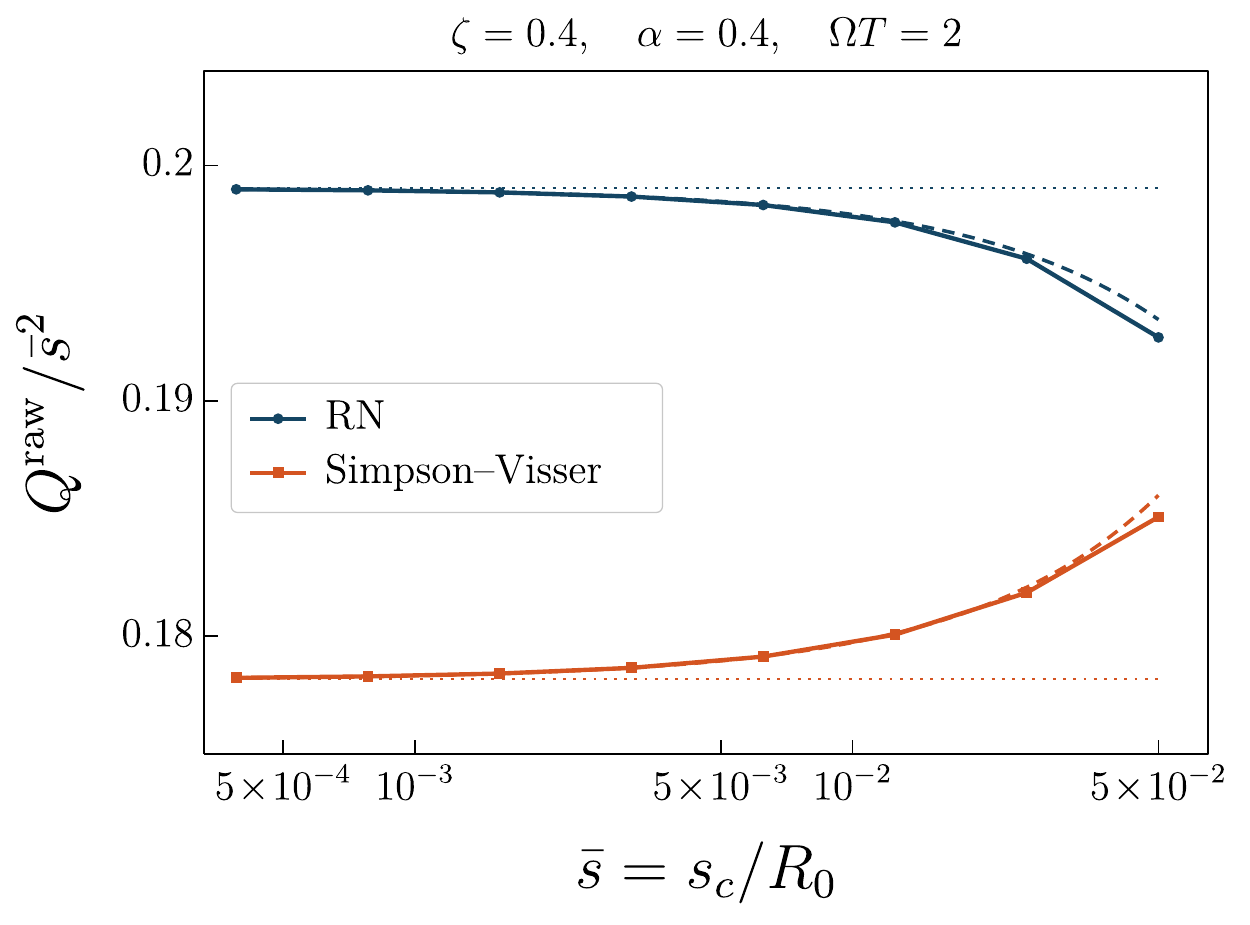}\end{minipage}\hfill\begin{minipage}[t]{0.48\linewidth}\centering\includegraphics[width=\linewidth]{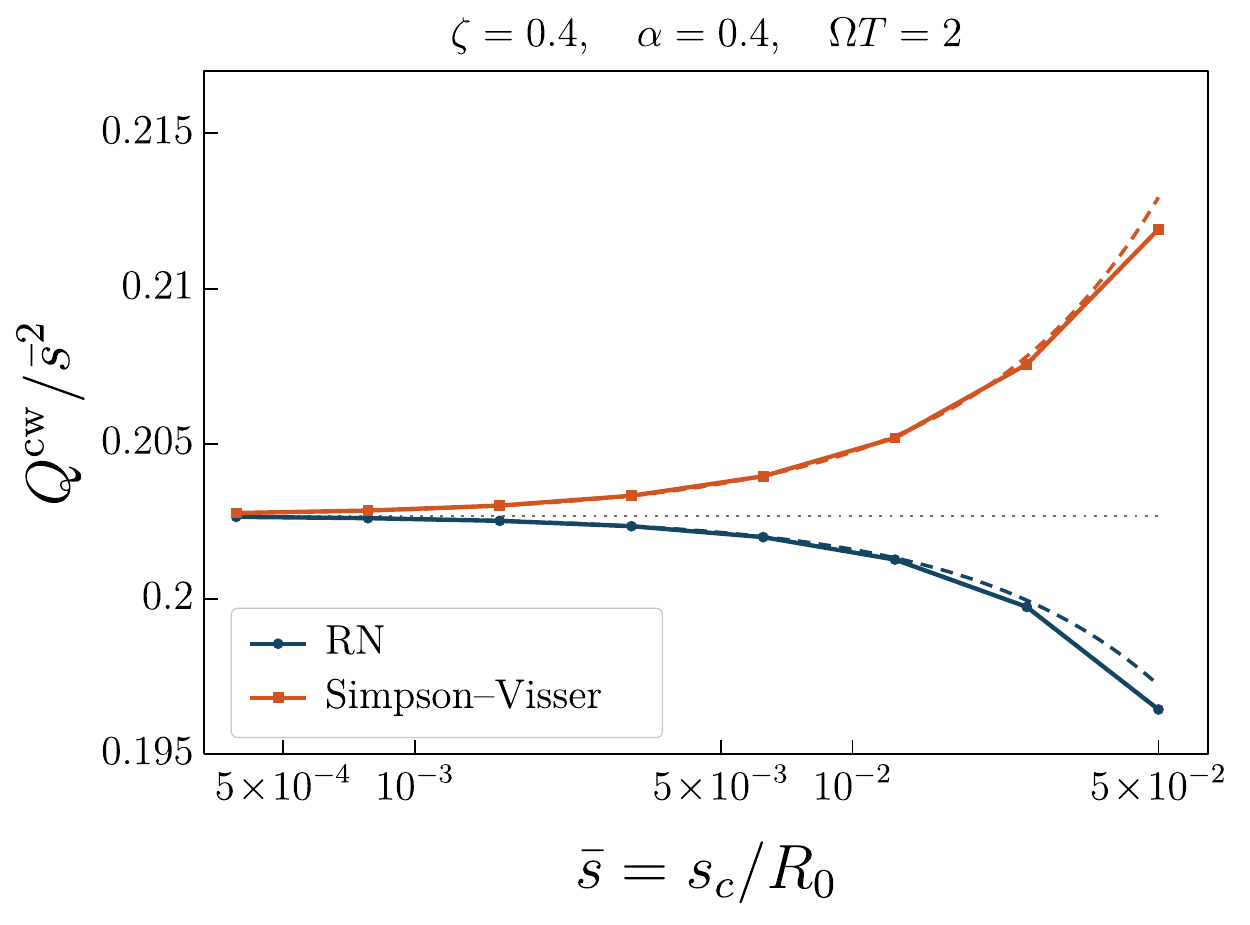}\end{minipage}
\caption{Approach of $Q_g/\bar s^2$ to the horizon for $\zeta=0.2$ (upper row) and $0.4$ (lower row). The left column uses unit efficiency and the right column a common transmission weight. The solid curves with circles (RN) or squares (SV) show the full interaction integrals. The dashed lines include the first regular correction, and the dotted lines give the leading limits. The horizontal axis is logarithmic, with $\alpha=0.4$ and $\Omega T=2$ held fixed.}
\label{fig:individual-scaling}
\end{figure}

Figure~\ref{fig:individual-scaling} tests the local expansion by decreasing $\bar s=s_c/R_0$ at fixed $\alpha=0.4$, $\omega=\Omega T=2$, and photon band. This sequence samples different atomic gaps, $\Omega R_0=\omega/(\alpha\bar s)$. Equation~\eqref{eq:individual-band-coefficients} gives
\begin{equation}
\frac{Q_g}{\bar s^2}=R_0^2B_g+R_0^3C_g\bar s+\mathcal O(\bar s^2). \label{eq:individual-scaling-plot}
\end{equation}
The full numerical integrals approach the analytic intercept and slope for each exterior. Under unit efficiency the leading coefficients differ, since they include the two transmission spectra. Equalizing the transmission weights makes the leading coefficients equal. The first regular coefficients still differ (Table~\ref{tab:individual-asymptotics}). At $\zeta=1/5$ the finite interaction gives $c_{\mathrm{RN}}-c_{\mathrm{SV}}=0.042994$ for the common weight, although instantaneous sampling gave equal resolved ratios through the same relative order. In Fig.~\ref{fig:individual-scaling} at $\zeta=0.2$, the full RN and SV ratios cross at $\bar s\simeq0.0442$ for unit efficiency and at $\bar s\simeq0.00953$ for equal propagation weights. In the latter case the two leading coefficients are equal and $c_{\mathrm{RN}}>c_{\mathrm{SV}}$. The RN ratio is larger sufficiently close to the horizon. Higher orders reverse the ordering by the reference center $\bar s=0.05$.

The same expansion describes a fixed physical gap if one also expands the interaction moments about $\omega=0$. Writing $B_g(\omega)$ and $C_g(\omega)$ for the coefficients at fixed $\alpha$, one obtains $Q_g=B_g(0)s_c^2+[C_g(0)+\alpha\Omega\,\partial_\omega B_g(0)]s_c^3+\mathcal O(s_c^4)$. The derivative accounts for the changing atomic phase across the shrinking window.

\begin{table}[htbp]
\caption{Intercept $b_g=R_0^2 B_g$ and slope $c_g=R_0^3 C_g$ of $Q_g/\bar s^2$ for $\alpha=0.4$, $\Omega T=2$, and the photon band $\nu R_0\in[0.45,1]$. Superscripts $\mathrm{raw}$ and $\mathrm{cw}$ denote unit efficiency and a common transmission weight, respectively.}
\label{tab:individual-asymptotics}
\begin{ruledtabular}
\begin{tabular}{ccrrrr}
$\zeta$ & Geometry & $b_g^{\mathrm{raw}}$ & $c_g^{\mathrm{raw}}$ & $b_g^{\mathrm{cw}}$ & $c_g^{\mathrm{cw}}$\\
0.2 & $\mathrm{RN}$ & 0.078353 & 0.696559 & 0.078695 & 0.691760 \\
0.2 & $\mathrm{SV}$ & 0.069052 & 0.757231 & 0.078695 & 0.648766 \\
0.4 & $\mathrm{RN}$ & 0.199032 & -0.111545 & 0.202688 & -0.109242 \\
0.4 & $\mathrm{SV}$ & 0.178179 & 0.156305 & 0.202688 & 0.205005 \\
\end{tabular}
\end{ruledtabular}
\end{table}

\FloatBarrier

\section{Atomic scales and interpretation}\label{sec:atomic-validity}

\subsection{Range of the dipole approximation}

Along the trajectory, the outgoing carrier phase $\mathrm{e}^{-\mathrm{i}\nu u}$ has angular frequency $\nu_{\mathrm{loc}}=\nu(\mathcal E+w)/f\simeq\nu/(\kappa s)$. For an atom of size $a_{\mathrm{at}}$, the dipole approximation requires small spatial variations of both the phase and the transverse amplitude across its extent. At the endpoint closest to crossing, $s_-=s_c-T$, the radial condition takes its most restrictive form,
\begin{equation*}
\frac{a_{\mathrm{at}}}{s_-}\max\!\left(1,\frac{\nu}{\kappa}\right)\ll1 .
\end{equation*}
Across the angular profile of the multipole, the corresponding condition is $a_{\mathrm{at}}\sqrt{L_\ell}/R_0\ll1$.

In the falling frame, the variation of the metric across the atom is small when $a_{\mathrm{at}}^2\max|\mathcal R_{\hat\alpha\hat\beta\hat\gamma\hat\delta}|\ll1$, where $\mathcal R_{\hat\alpha\hat\beta\hat\gamma\hat\delta}$ is the Riemann tensor in that frame. The tidal perturbation of the internal Hamiltonian is $\delta H_{\mathrm{tidal}}=\mu\mathcal R_{\hat0\hat i\hat0\hat j}\hat r^{\hat i}\hat r^{\hat j}/2$, where $\mu$ is the internal reduced mass and $\hat r^{\hat i}$ is the internal position operator \cite{ParkerPimentel1982,ExirifardKarimi2022}. The associated energy shift is small compared with the gap when $\mu a_{\mathrm{at}}^2\max|\mathcal R_{\hat0\hat i\hat0\hat j}|/\Omega\ll1$. Perturbation theory also requires $P_a^{\mathrm{fluc}}\ll1$, where $P_a^{\mathrm{fluc}}$ includes all photon outcomes for the prepared dipole, as in Appendix~\ref{app:inclusive}. A finite atom probes the range of $s$ in which these inequalities, small recoil, and the local expansion hold together.

For example, take $R_0=3\times10^{-5}\,\mathrm m$, $\zeta=0.4$, and the reference settings of Sec.~\ref{sec:reference-settings} at $\Omega R_0/c=100$. Restoring units gives $\hbar\Omega=0.658\,\mathrm{eV}$, $s_c=5.00\times10^{-15}\,\mathrm s$, and $T=2.00\times10^{-15}\,\mathrm s$. The band spans $\nu/\kappa=2.25$ to 5. Along this exterior interval the outgoing phase has $\nu_{\mathrm{loc}}\lesssim1.8\times10^{15}\,\mathrm{s}^{-1}$.

For an illustrative transition take $a_{\mathrm{at}}=5\times10^{-11}\,\mathrm m$, $\mu=m_{\mathrm e}m_{\mathrm p}/(m_{\mathrm e}+m_{\mathrm p})$, and total mass $m_{\mathrm{at}}\simeq m_{\mathrm p}$, where $m_{\mathrm e}$ and $m_{\mathrm p}$ are the electron and proton masses. This gives $a_{\mathrm{at}}/(c s_-)\simeq5.6\times10^{-5}$, $a_{\mathrm{at}}\nu_{\mathrm{loc}}/c\lesssim3\times10^{-4}$ and $a_{\mathrm{at}}/R_0=1.67\times10^{-6}$. Using $2/R_0^2$ as a conservative tidal curvature scale gives
\begin{equation*}
\frac{|\delta E_{\mathrm{tidal}}|}{\hbar\Omega}
\lesssim \frac{\mu c^2a_{\mathrm{at}}^2}{R_0^2\hbar\Omega}
=2.2\times10^{-6}.
\end{equation*}
The recoil energy satisfies $E_{\mathrm{recoil}}\lesssim(\hbar\nu_{\mathrm{loc}})^2/(2m_{\mathrm{at}}c^2)$, giving $E_{\mathrm{recoil}}/(\hbar\Omega)\lesssim1.2\times10^{-9}$.

For an electric dipole matrix element of order $e a_{\mathrm{at}}$, $d/R_0\simeq\sqrt{4\pi\alpha_{\mathrm{em}}}\,a_{\mathrm{at}}/R_0\simeq5.0\times10^{-7}$, where $\alpha_{\mathrm{em}}$ is the fine structure constant. The transverse entries in Table~\ref{tab:joint-counts} give probabilities of order $10^{-16}$ per atom in this example. It is important to mention that this probability refers to the selected frequency band and multipole.

\subsection{The field state and the selected photon}

The Boulware state is empty in the exterior scattering basis and singular at the horizon \cite{Boulware1975}. Every interaction considered here begins and ends outside the horizon. The local limiting coefficients describe a sequence of exterior measurements on a fixed background. Appendix~\ref{app:inclusive} gives the occupation factors for inclusive atomic probabilities in other stationary states.

During the finite interaction, a term in the dipole Hamiltonian raises the atom and creates a photon. The prescribed switching can supply energy, and the calculation treats the trajectory as given. A photon counter at infinity selects the outgoing part of the resulting field. The preference for a transverse dipole describes this selected field in the falling frame. Also, the distinction between geometries appears in the regular coefficients of the ratio and in the frequency dependence of transmission. Finally, a parity measurement gives a further check of the local Maxwell field (Appendix~\ref{sec:parity-contrast}).

\section{Conclusions}

We calculated the joint probability that a falling atom was excited and a Maxwell photon reached future null infinity. A radial dipole and a transverse dipole sampled different components of the same outgoing multipole. The radial field remained finite in magnitude near the horizon, while the transverse field grew inversely with the remaining proper time. This difference fixed the leading quadratic dependence of their count ratio on the proper time at the center of the interaction.

The first regular correction distinguished two properties of the horizon geometry. Instantaneous sampling measured a single combination of the curvature of the radial spacetime and the variation of the symmetry sphere area. In matched RN and SV exteriors this combination agreed at $2\kappa R_0=1/5$ for every resolved photon frequency. A finite interaction removed the degeneracy. Two frequencies gave independent combinations of the horizon coefficients. At fixed atomic gap the reconstructed horizon Ricci scalars approached $0$ for RN and $24/(25R_0^2)$ for SV. The transverse photon spectrum also supplied the weights for the same inference in finite frequency intervals.

At a resolved frequency the two orientations shared the same transmission factor. Across a finite band the transverse photon counts set the weight of each resolved ratio. For $2\kappa R_0=0.4$, the RN ratio exceeded the SV ratio by $4.12\%$ in the broad band and fell below it by $5.41\%$ when the same counter was narrowed. The atomic gap, interaction interval, and horizon data were identical in the two comparisons. In other words, the bandwidth dependence showed how the exterior transmission and the two local spectra together determined the ordering of the integrated counts.


\appendix

\section{Parity of the detected photon} \label{sec:parity-contrast}

The same measurement can resolve the parity of the photon emitted by a transverse dipole. Let $P_{\mathrm E}$ and $P_{\mathrm M}$ denote the two transverse probability densities at fixed $(\nu,\ell)$, summed over $m$ with equal efficiencies. Write $D=(P_{\mathrm E}-P_{\mathrm M})/(P_{\mathrm E}+P_{\mathrm M})$. In the instantaneous sampling limit, the angular factors in Eqs.~\eqref{eq:coincidence-radial-exact} and~\eqref{eq:coincidence-transverse-exact} give $D/Q_{\nu\ell}=(|f_{\perp\mathrm E}|^2-|f_{\perp\mathrm M}|^2)/(2L_\ell|f_\parallel|^2)$. The two cross terms are equal. Using $\mathcal E^2-w^2=f$ in Eq.~\eqref{eq:trajectory-electric-amplitudes}, we obtain the exact pointwise identity
\begin{equation}
\frac{D}{Q_{\nu\ell}}=\frac{R^2}{2 L_\ell f}\left(\left|\frac{\partial_z p}{p}\right|^2-\nu^2\right)
=\frac{R^2}{2 L_\ell}\left[2\nu\,\operatorname{Im}\frac{y'}{y}+f\left|\frac{y'}{y}\right|^2\right],
\label{eq:point-parity-orientation}
\end{equation}
where $p=\mathrm{e}^{\mathrm{i}\nu z}y$ up to a constant. At a given radius this combination is independent of the infall energy and the transmission amplitude. At the horizon $y'/y\to c_1=U_0/(k+2\mathrm{i}\nu)$, so
\begin{equation}
\lim_{s_c\to0^+}\frac{D}{Q_{\nu\ell}}=-\frac{2\nu^2}{k^2+4\nu^2}
=-\frac{\nu^2}{2(\kappa^2+\nu^2)}.
\label{eq:parity-orientation-horizon}
\end{equation}
At a known photon frequency this limit determines the surface gravity independently of the multipole and horizon area. Writing $H=\lim_{s_c\to0^+}(-2D/Q_{\nu\ell})$ in the instantaneous sampling limit, one obtains $\kappa=\nu\sqrt{H^{-1}-1}$. Since $Q_{\nu\ell}>0$, the magnetic parity count exceeds the electric parity count sufficiently close to the horizon. The excess is of relative order $s_c^2$.

A finite interaction preserves the phase of each parity amplitude before squaring. The exact difference $\widehat f_{\perp\mathrm E}-\widehat f_{\perp\mathrm M}=\mathrm{e}^{-\mathrm{i}\nu u} f y'/[R(\mathcal E+w)]$ starts at order $s$ after the outgoing phase is removed. For a fixed scaled interaction, with $J_{-1}$ away from a zero, this gives $D=\operatorname{Re}[k^2 c_1J_1/(4\mathrm{i}\nu J_{-1})]+\mathcal O(s_c^3)$. The pointwise limit in Eq.~\eqref{eq:parity-orientation-horizon} corresponds to taking the sampling limit at each exterior point before sending $s_c$ to zero.


\section{Inclusive electric correlations and atomic probabilities} \label{app:inclusive}

An atomic measurement that sums over all final photon states samples the connected electric correlation $W_{\hat i\hat j}(\tau,\tau')=\langle\delta E_{\hat i}(\tau)\delta E_{\hat j}(\tau')\rangle$, where $\delta E_{\hat i}=E_{\hat i}-\langle E_{\hat i}\rangle$. The corresponding response is
\begin{equation}
\mathcal F_{\hat i\hat j}(\Omega)=\int\mathrm{d}\tau\,\mathrm{d}\tau'\,\chi(\tau)\chi(\tau')\mathrm{e}^{-\mathrm{i}\Omega(\tau-\tau')}W_{\hat i\hat j}(\tau,\tau').
\label{eq:connected-electric-wightman}
\end{equation}
The probe used in the main text has zero mean. Suppose the occupations $n_{\lambda\sigma\ell}(\nu)$ are diagonal in the scattering basis and independent of $m$, with vanishing anomalous correlations. The angular sums give $W_{\hat i\hat j}=\operatorname{diag}(W_\parallel,W_\perp,W_\perp)$. Its two independent components are
\begin{align}
W_\parallel(\tau,\tau') &=\sum_{\lambda}\sum_{\ell=1}^{\infty} \frac{(2\ell+1)L_\ell}{16\pi^2} \int_0^\infty\frac{\mathrm{d}\nu}{\nu} \mathscr K_{n_{\lambda\mathrm E\ell}(\nu)} [f_{\nu\ell,\parallel}^{\lambda}](\tau,\tau'), \label{eq:parallel-wightman-exact}\\ W_\perp(\tau,\tau') &=\sum_{\lambda}\sum_{\ell=1}^{\infty} \frac{2\ell+1}{32\pi^2} \int_0^\infty\frac{\mathrm{d}\nu}{\nu} \sum_{\sigma=\mathrm E,\mathrm M} \mathscr K_{n_{\lambda\sigma\ell}(\nu)} [f_{\nu\ell,\perp\sigma}^{\lambda}](\tau,\tau'), \label{eq:perpendicular-wightman-exact}
\end{align}
where $\lambda=\mathrm{in},\mathrm{up}$ and $\mathscr K_n[f](\tau,\tau')=(1+n)f(\tau)f^*(\tau')+nf^*(\tau)f(\tau')$. For either parity the Boulware vacuum has $n_{\mathrm{in}}=n_{\mathrm{up}}=0$. In the Hartle--Hawking state both occupations equal $n_{\mathrm B}(\nu)=(\mathrm{e}^{2\pi\nu/\kappa}-1)^{-1}$, and in the Unruh state $n_{\mathrm{in}}=0$, $n_{\mathrm{up}}=n_{\mathrm B}$ \cite{Boulware1975,HartleHawking1976,Unruh1976}. These occupations refer to the exterior support of $\chi$. For a scalar field in a rotating bumblebee geometry, the Unruh state occupations and the radial transmission probabilities give the contribution of individual modes to the emitted energy spectrum \cite{AraujoRotatingUnruh}.

For each physical mode we integrate its electric amplitude along the orbit,
\begin{equation}
\mathcal I_{\nu\ell,a}^{\lambda}(\Omega)=\int\mathrm{d}\tau\,\chi(\tau)\mathrm{e}^{-\mathrm{i}\Omega\tau}f_{\nu\ell,a}^{\lambda}(\tau),
\label{eq:response-mode-integrals}
\end{equation}
where $a=\parallel,\perp\mathrm E,\perp\mathrm M$. The two orientations give the inclusive probabilities $P_a^{\mathrm{fluc}}=d^2\mathcal F_{aa}(\Omega)$,
\begin{align}
P_\parallel^{\mathrm{fluc}} &=d^2\sum_{\lambda}\sum_{\ell=1}^{\infty} \frac{(2\ell+1)L_\ell}{16\pi^2} \int_0^\infty\frac{\mathrm{d}\nu}{\nu} \left[(1+n_{\lambda\mathrm E\ell}) |\mathcal I_{\nu\ell,\parallel}^{\lambda}(\Omega)|^2 +n_{\lambda\mathrm E\ell} |\mathcal I_{\nu\ell,\parallel}^{\lambda}(-\Omega)|^2\right], \label{eq:parallel-probability-exact}\\ P_\perp^{\mathrm{fluc}} &=d^2\sum_{\lambda}\sum_{\ell=1}^{\infty} \frac{2\ell+1}{32\pi^2} \int_0^\infty\frac{\mathrm{d}\nu}{\nu} \sum_{\sigma=\mathrm E,\mathrm M} \left[(1+n_{\lambda\sigma\ell}) |\mathcal I_{\nu\ell,\perp\sigma}^{\lambda}(\Omega)|^2 +n_{\lambda\sigma\ell} |\mathcal I_{\nu\ell,\perp\sigma}^{\lambda}(-\Omega)|^2\right], \label{eq:perpendicular-probability-exact}
\end{align}
where the occupations are evaluated at $\nu$. In the Boulware vacuum, unitarity of the scattering matrix gives the same inclusive sum in the $\mathrm{out}$ and future horizon channels as in the $\mathrm{in}$ and $\mathrm{up}$ channels. Equation~\eqref{eq:outgoing-photon-effect} selects the outgoing part of this sum for the specified $\mathcal B$ and $\ell$.

\section{Inertial normalization in Minkowski space} \label{sec:flat-em-check}

For an inertial atom at rest in the Minkowski vacuum, let $s$ denote the proper time difference and $\boldsymbol k$ the photon wave vector, with $k=|\boldsymbol k|$ and $\hat{\boldsymbol k}=\boldsymbol k/k$. The angular integral of $\delta_{ij}-\hat k_i\hat k_j$ is $8\pi\delta_{ij}/3$, so the plane wave expansion gives
\begin{equation}
W_{ij}(s)=\int\frac{\mathrm{d}^3\boldsymbol k}{(2\pi)^3}\frac{k}{2}(\delta_{ij}-\hat k_i\hat k_j)\mathrm{e}^{-\mathrm{i}k(s-\mathrm{i}0)}
=\frac{\delta_{ij}}{\pi^2(s-\mathrm{i}0)^4}.
\label{eq:flat-electric-wightman}
\end{equation}
All three dipole orientations have the same excitation probability,
\begin{equation}
P_i^{\mathrm{flat}}=\frac{d^2}{6\pi^2}\int_0^\infty\mathrm{d}\nu\,\nu^3|\widetilde\chi(\Omega+\nu)|^2,
\label{eq:flat-switched-probability}
\end{equation}
where $\widetilde\chi(\omega)=\int\mathrm{d}\tau\,\chi(\tau)\mathrm{e}^{-\mathrm{i}\omega\tau}$ is the Fourier transform of the switching function. In the stationary limit the excitation rate vanishes for $\Omega>0$ and the deexcitation rate is $d^2|\Omega|^3/(3\pi)$.

The spherical modes give a separate check on both angular weights. In flat space the regular radial functions are $p_{\nu\ell}=2\nu R j_\ell(\nu R)$ up to a phase, where $j_\ell$ is a spherical Bessel function and the incident amplitude has unit modulus. At the origin only $\ell=1$ contributes to the electric field. Since $j_1(q)=q/3+\mathcal O(q^3)$, the three amplitudes in Eq.~\eqref{eq:trajectory-electric-amplitudes}, with their common temporal phase removed, approach $2\nu^2/3$, $4\nu^2/3$, and $0$ for $\parallel$, $\perp\mathrm E$, and $\perp\mathrm M$, respectively. The regular half line has one radial channel. Substitution in Eqs.~\eqref{eq:parallel-wightman-exact} and~\eqref{eq:perpendicular-wightman-exact} gives the same spectral density $\nu^3/(6\pi^2)$ for each dipole, in agreement with Eq.~\eqref{eq:flat-switched-probability}.

\section{Local solution at the horizon}\label{app:recurrence}

For the analytic RN and SV exteriors, expand the lapse as $f(x)=\sum_{j\geq1}\varphi_jx^j$, where $\varphi_1=k$ and $\varphi_2=f_2/2$. The potential factor $U(x)=L_\ell/R(x)^2$ has coefficients $U_j$ in the expansion $U(x)=\sum_{j\geq0}U_jx^j$. Substituting $y(x)=\sum_{n\geq0}c_nx^n$, normalized by $c_0=1$, in $(fy')'+2\mathrm{i}\nu y'-Uy=0$ gives
\begin{equation}
c_{n+1}=
\frac{\displaystyle\sum_{j=0}^{n}U_jc_{n-j}
 -(n+1)\displaystyle\sum_{j=2}^{n+1}\varphi_j(n-j+2)c_{n-j+2}}
 {(n+1)[k(n+1)+2\mathrm{i}\nu]} .
\label{eq:full-frobenius-recurrence}
\end{equation}
The second sum vanishes at $n=0$, giving $c_1=U_0/(k+2\mathrm{i}\nu)$. For RN, $R=R_0+x$. For SV, $R^2=R_0^2+2\zeta R_0x+x^2$ and $f=1-R_0/R$. These relations determine the metric coefficients at each order. For a smooth metric, the same recurrence gives each finite Taylor coefficient for which the derivatives exist.

\section{Numerical calculation}\label{app:numerical-method}

We used xAct in Mathematica \cite{YllanesMartinGarciaxCoba,MartinGarcia2008xPerm} to calculate the electric field components in the freely falling frame and the Ricci scalar at the horizon.


\subsection{Propagation and matching at large radius}\label{app:asymptotic-jost}

The solution $h=\mathrm{e}^{-\mathrm{i}\nu z}y^*$ has unit ingoing amplitude at the horizon, where $z$ is the tortoise coordinate. We advance the radius according to $\mathrm{d}x/\mathrm{d}z=f$ and evolve the mode with its derivative $q$,
\begin{equation}
\frac{\mathrm{d}h}{\mathrm{d}z}=q,\qquad
\frac{\mathrm{d}q}{\mathrm{d}z}=(V_\ell-\nu^2)h.
\label{eq:scattering-first-order}
\end{equation}
At $x_0=10^{-6}R_0$ we choose the tortoise phase so that $h=y^*$ and $q=-\mathrm{i}\nu y^*+f\,\mathrm{d}y^*/\mathrm{d}x$. Conservation of $-\operatorname{Im}(h^*q)/\nu=1$ checks the propagation. An independent Mathematica calculation integrates Eq.~\eqref{eq:scattering-first-order} to $R_{\max}=200R_0$ with an adaptive eighth order Runge--Kutta method.

To account for the centrifugal potential at the matching radius, write $p_\sigma=\mathrm{e}^{\mathrm{i}\sigma\nu z}y_\sigma(R)$, with $\sigma=+1$ for an outgoing wave and $\sigma=-1$ for an ingoing wave. In the areal radius the radial equation takes the form
\begin{equation}
g\frac{\mathrm{d}^2y_\sigma}{\mathrm{d}R^2}
 +\left(\frac{\mathrm{d}g}{\mathrm{d}R}+2\mathrm{i}\sigma\nu\right)
 \frac{\mathrm{d}y_\sigma}{\mathrm{d}R}
 -\frac{L_\ell}{DR^2}y_\sigma=0,
\end{equation}
where $D=\mathrm{d}R/\mathrm{d}x$ and $g=fD=\mathrm{d}R/\mathrm{d}z$. At fixed $\nu>0$ we seek a solution $y_\sigma\sim\sum_{n\geq0}b_n^\sigma R^{-n}$ with $b_0^\sigma=1$. Expanding $g=\sum_{j\geq0}g_jR^{-j}$ and $D^{-1}=\sum_{j\geq0}H_jR^{-j}$ and matching the terms of order $R^{-N-2}$ gives
\begin{equation}
b_{N+1}^{\sigma}=
\frac{(N+1)\displaystyle\sum_{j=0}^{N}(N-j)g_jb_{N-j}^{\sigma}
 -L_\ell\displaystyle\sum_{j=0}^{N}H_jb_{N-j}^{\sigma}}
 {2\mathrm{i}\sigma\nu(N+1)} .
\label{eq:asymptotic-jost-recurrence}
\end{equation}
For RN, $g=1-2M/R+Q_{\mathrm e}^2/R^2$ and $D^{-1}=1$. For SV, $g=(1-2M/R)\sqrt{1-a^2/R^2}$ and $D^{-1}=(1-a^2/R^2)^{-1/2}$. We use terms through $R^{-6}$. At $R_{\max}$ set $h_\sigma=y_\sigma$ and $q_\sigma=\mathrm{i}\sigma\nu y_\sigma+g\,\mathrm{d}y_\sigma/\mathrm{d}R$. Matching the mode and its derivative gives the incident amplitude
\begin{equation}
|A_{\mathrm{in}}|=\left|\frac{h q_+-q h_+}{h_-q_+-q_-h_+}\right|.
\end{equation}
The transmission probability is $\Gamma_{\nu\ell}=|A_{\mathrm{in}}|^{-2}$. The phases $\mathrm{e}^{\mathrm{i}\sigma\nu z(R_{\max})}$ cancel from these magnitudes.


\subsection{Atomic trajectory and response}

The remaining proper time along the trajectory is
\begin{equation}
s(x)=\int_0^x\frac{\mathrm{d}\bar x}{\sqrt{\mathcal E^2-f(\bar x)}}.
\label{eq:numerical-trajectory-quadratures}
\end{equation}
In the Mathematica calculation we invert $s(x)$ at the proper time quadrature points. The outgoing coordinate $u=t-z$ obeys $\mathrm{d}u/\mathrm{d}x=-(\mathcal E/w+1)/f$, where $w=\sqrt{\mathcal E^2-f}$. We extract its logarithmic term and integrate the regular part. At each quadrature point the radial field amplitude is $\widehat f_\parallel=\mathrm{e}^{-\mathrm{i}\nu u}y/R^2$. The two transverse amplitudes are
\begin{equation}
\begin{aligned}
\widehat f_{\perp\mathrm E}&=\frac{\mathrm{e}^{-\mathrm{i}\nu u}}{R}
 \left[\frac{\mathrm{i}\nu(\mathcal E+w)}{f}y+\mathcal E y'\right],\\
\widehat f_{\perp\mathrm M}&=\frac{\mathrm{e}^{-\mathrm{i}\nu u}}{R}
 \left[\frac{\mathrm{i}\nu(\mathcal E+w)}{f}y+w y'\right],
\end{aligned}
\label{eq:numerical-fields}
\end{equation}
where the prime denotes $\mathrm{d}/\mathrm{d}x$. The quadrature includes the atomic phase $\mathrm{e}^{\mathrm{i}\Omega s}$ at every point. The Mathematica calculation used 48 local series coefficients and Gauss--Legendre quadratures with 192 proper time nodes and 128 frequency nodes. We rendered all panels in Mathematica using the numerical data supplied under request.


\subsection{ Further numerical verifications (checks)}

The supplemental implementation computes the absolute responses and the coefficients of the band expansion directly from the metric functions. It propagates Eq.~\eqref{eq:scattering-first-order} with a fourth order fixed step Runge--Kutta method and integrates $x(s)$ and $u(s)$ directly across the interaction interval. The integration of $u(s)$ starts at its exterior lower endpoint, where its additive constant is arbitrary. The default calculation uses $\Delta z=0.025R_0$, $R_{\max}=200R_0$, local order 40, and 48 frequency and 96 proper time nodes. A second calculation uses $\Delta z=0.0125R_0$, $R_{\max}=400R_0$, local order 48, and 64 frequency and 160 proper time nodes. For the reference cases the changes between these calculations were below $9\times10^{-9}$ in each absolute response, $3\times10^{-9}$ in the orientation ratio, and $9\times10^{-9}$ in the expansion coefficients, all relative to the respective values. The largest absolute deviation of the normalized scattering flux from unity fell from $3.7\times10^{-8}$ to $2.0\times10^{-9}$. At each of 3001 frequencies across the broad band we also evaluated the local resolved ratio directly, where transmission cancels. Refining the time quadrature and the local series at five frequencies changed the resolved ratios by less than $2.1\times10^{-13}$ in relative value. Both scattering calculations reproduced every displayed digit in Tables~\ref{tab:joint-counts} and~\ref{tab:individual-asymptotics}.

The tabulated quantity $\Pi_a=R_0^2\mathcal P_a/d^2$ gives the physical probability through $\mathcal P_a=(d/R_0)^2\Pi_a$. For the common transmission weight, the supplemental count columns include the attenuation $\gamma=0.01$. The smallest sampled transmission across the reference cases, including the band endpoints, was $0.1606$. In this manner, the chosen attenuation lies well below the transmissions found on the numerical grid.

\subsection{Recovery from two finite photon intervals}\label{app:tagged-bins}

Consider two finite bands measured at unit efficiency for both exteriors. In an interval $\mathcal B$, record the radial coincidence probability $P_\parallel(\mathcal B)$ and the photon frequencies of the transverse coincidences. Both counts are normalized per prepared atom. With $\bar s=s_c/R_0$, let $I_{\mathcal B}=\int_{\mathcal B}Q_0\,\mathrm{d}P_\perp$. Weighting Eq.~\eqref{eq:single-geometry-sensitivity} by the measured transverse spectrum gives
\begin{equation}
Y_{\mathcal B}=
\frac{P_\parallel(\mathcal B)-\int_{\mathcal B}Q_0(1+K_\chi)\,\mathrm{d}P_\perp}
{\mathcal E\bar s I_{\mathcal B}}
=\boldsymbol w_{\mathcal B}\boldsymbol g+\mathcal O(\bar s),
\label{eq:tagged-band-inference}
\end{equation}
where $\boldsymbol w_{\mathcal B}=I_{\mathcal B}^{-1}\int_{\mathcal B}Q_0\boldsymbol w(\nu)\,\mathrm{d}P_\perp$ is the weighted response row. The distribution of registered transverse photons supplies the propagation weight in both integrals. For $\nu R_0\in[0.48,0.52]$ and $[0.58,0.62]$, the full mode probabilities at $\zeta=1/5$, $\alpha=0.4$, $\Omega T=2$ and $\bar s=2\times10^{-5}$ give a condition number of $4.34$ in each exterior. Inverting the counts gives $(0.9991,5.9969)$ for RN and $(0.1996,4.3986)$ for SV, compared with the metric values $(1,6)$ and $(0.2,4.4)$. With transverse frequencies rounded to channels of width $\delta\nu R_0=10^{-4}$ inside each band, the corresponding estimates are $(0.9988,5.9979)$ and $(0.1994,4.3983)$. 

Using the fixed gap $\Omega R_0=100$ and the pair of window centers $(0.0004,0.0002)$ from Table~\ref{tab:ricci-recovery}, we also take bands $[0.48,0.52]$ and $[0.98,1.02]$ in $\nu R_0$. For the same channel width $\delta\nu R_0=10^{-4}$, the extrapolated values of $R_0^2\mathcal R_H^{(4)}$ are $-0.000100$ for RN and $0.959950$ for SV. Continuous frequency tags in these two bands give $-0.000102$ and $0.959918$, respectively. Halving the channel width reduces the change relative to continuous tags by a factor of approximately four in each exterior. The calculation uses mean counts throughout.

Assigning every event the center frequency of the whole band gives a relative spectral correction of order $(R_0\Delta\nu)^2$ for a symmetric band with smooth spectra near its center, as in Eq.~\eqref{eq:band-finite-gate-slope}. The division by $\bar s$ in $Y$ amplifies this correction. Equation~\eqref{eq:tagged-band-inference} uses the frequencies recorded within the band.

\subsection{Reference values at fixed atomic gap}\label{app:reference-counts}

Table~\ref{tab:joint-counts} uses unit efficiency over the band $\nu R_0\in[0.45,1]$. The two calculations at $\zeta=1$ give the same Schwarzschild response for both dipoles.

\begin{table}[htbp]
\caption{Joint response coefficients and radial to transverse ratio for $\Omega R_0=100$, $\nu R_0\in[0.45,1]$, and unit photon efficiency. The transverse coefficient refers to one prepared dipole.}
\label{tab:joint-counts}
\begin{ruledtabular}
\begin{tabular}{ccrrr}
$\zeta$ & Geometry & $10^7\Pi_\parallel$ & $10^4\Pi_\perp$ & $10^3Q$\\
0.2 & $\mathrm{RN}$ & 0.516888 & 2.132664 & 0.242367 \\
0.2 & $\mathrm{SV}$ & 0.322323 & 1.311143 & 0.245834 \\
0.4 & $\mathrm{RN}$ & 2.620826 & 5.440245 & 0.481748 \\
0.4 & $\mathrm{SV}$ & 2.214559 & 4.786326 & 0.462685 \\
0.8 & $\mathrm{RN}$ & 5.006292 & 3.599563 & 1.390806 \\
0.8 & $\mathrm{SV}$ & 4.779665 & 3.452469 & 1.384419 \\
1.0 & $\mathrm{RN}$ & 5.354402 & 2.656616 & 2.015497 \\
1.0 & $\mathrm{SV}$ & 5.354402 & 2.656616 & 2.015497 \\
\end{tabular}
\end{ruledtabular}
\end{table}

\FloatBarrier

\section*{Acknowledgments}
A. A. Ara\'{u}jo Filho acknowledges support from the Conselho Nacional de Desenvolvimento Cient\'{i}fico e Tecnol\'{o}gico (CNPq), grant 150223/2025-0.

\section*{Data Availability Statement}
The supplemental material includes both symbolic calculations in xCoba, the numerical data and routines for all figures and tables, and the Mathematica plotting source. It also includes the scripts for reconstructing the horizon curvature from photon counts. The independent Mathematica integration of the scattering equation is available from the corresponding author upon reasonable request.
\bibliography{main}
\end{document}